\documentclass[aps,twocolumn,superscriptaddress,nofootinbib]{revtex4-2}
\usepackage{graphicx}  
\usepackage{dcolumn}   
\usepackage{bm}        
\usepackage{amssymb}   
\usepackage{amsmath}
\usepackage{amsfonts}
\usepackage[colorlinks=true,linkcolor=cyan, citecolor=red]{hyperref}
\usepackage{tikz}
\usetikzlibrary{shapes,arrows}
\usepackage{siunitx}
\usepackage{physics}
\usepackage{hhline} 
\usepackage{booktabs}
\usepackage{subcaption}
\usepackage{float}
\usepackage{multirow}
\usepackage{caption}
\usepackage{hyperref}
\newcommand{\be}{\begin{equation}}
\newcommand{\ee}{\end{equation}}
\newcommand{\bea}{\begin{eqnarray}}
\newcommand{\eea}{\end{eqnarray}}
\newcommand{\ba}{\begin{aligned}}
\newcommand{\ea}{\end{aligned}}

\begin{document}
\title{QPOs and Observational constraints on Quantum corrected Schwarzschild black hole within EFT framework}


\author{Vishnu Rajagopal}
\email{vishnurajagopal.anayath@gmail.com}
\affiliation{Department of Physics and Synergetic Innovation\\
Center for Quantum Effects and Applications,\\
Hunan Normal University, Changsha, Hunan 410081, China}

\author{Suman Kumar Panja}
\email{sumanpanja19@gmail.com}
\affiliation{Wilczek Quantum Center, Shanghai Institute for Advanced Studies, Shanghai 201315, China}
\affiliation{University of Science and Technology of China, Hefei 230026, China}
\begin{abstract}

We investigate the geodesic structure, quasi-periodic oscillations (QPOs), and accretion-disk properties of a quantum corrected Schwarzschild black hole obtained from the non-local effective action of quantum gravity at one loop, within the effective field theory (EFT) framework. The quantum correction is controlled by a single Wilson coefficient $\gamma$, which introduces competing $1/r^3$ and $1/r^4$ corrections to the metric. We derive the effective potential, the energy and angular momentum of circular orbits, and the innermost stable circular orbit (ISCO), and show that $\gamma>0$ pushes the ISCO outward while $\gamma<0$ pulls it inward. We then compute the orbital and radial epicyclic frequencies and construct the twin-peak QPO frequencies of the relativistic precession (RP), warped disk (WD), and epicyclic resonance (ER3) models. Using a Bayesian Markov Chain Monte Carlo (MCMC) analysis of the twin-peak QPOs of GRO~J1655-40, XTE~J1550-564, XTE~J1859+226, GRS~1915+105, H1743-322, M82~X-1 and Sgr~A$^\star$, we constrain the BH mass, the orbital radius, and the quantum parameter. The posteriors favor negative values, $-9.7\times10^{-3}\lesssim\gamma/M^2\lesssim-4.9\times10^{-3}$, with all inferred QPO orbits lying outside the ISCO; among the three models, the RP model yields masses most consistent with the dynamical measurements. Finally, within the Novikov-Thorne thin-disk model, we show that a negative (positive) $\gamma$ makes the accretion disk hotter (cooler) and more (less) luminous than in the Schwarzschild case, with the effects confined to the inner disk. Overall, QPO timing provides a direct strong-field test of EFT-based quantum corrections to black hole geometries.

\end{abstract}

\maketitle

\section{Introduction}

General relativity is regarded as one of the most successful theoretical frameworks, providing a geometrical description of gravity through Einstein’s equations, whose solutions give rise to objects such as BHs \cite{Penrose:1964wq,Hawking:1970zqf}. BHs occupy a central position in modern theoretical physics, offering deep insight into the interplay between gravity and quantum theory. The recent detection of gravitational waves (GWs) from a binary BH merger by the LIGO collaboration provided a groundbreaking validation of general relativity \cite{PhysRevLett.116.061102}. Later on, the Event Horizon Telescope (EHT) captured the images of supermassive BHs such as M87* and Sgr A*, located at the centers of the M87 and Milky Way galaxies, respectively \cite{Akiyama_2019a,Akiyama_2019b,Akiyama_2019c,Akiyama_2019d,Akiyama_2019e,Akiyama_2019f,EventHorizonTelescopeCollaboration2022}. Studying BHs has subsequently offered valuable insights in understanding the complex and dynamic nature of our universe.

However, standard general relativity faces a major concern, as it does not take into account quantum effects, making it difficult to provide a microscopic description of gravity and motivating the formulation of a quantum gravity theory \cite{Rovelli:2004tv}. Although a complete self-consistent quantum gravity theory is yet to be formulated, various approaches have been devised to reconcile gravity with quantum mechanics \cite{Becker:2006dvp,Ashtekar:2021kfp,Percacci:2017fkn,Bombelli:1987aa,Connes:1994yd}. In this scenario, general relativity can be treated as an effective quantum theory at low energies within an effective field theory (EFT) framework, where higher-curvature terms are incorporated into the standard Einstein-Hilbert action and high-energy effects are encoded in its Wilson coefficients \cite{Donoghue:1994dn,Burgess:2003jk}. Following this, quantum corrections to the Schwarzschild and Kerr BHs were calculated in \cite{Bjerrum-Bohr:2002fji}. An effective action of quantum gravity containing non-local terms was later constructed within this EFT framework by integrating out the matter degree of freedom and graviton fluctuations at the one-loop level \cite{El-Menoufi:2015cqw,El-Menoufi:2017kew}. These non-local terms were subsequently shown to produce quantum corrections to the BH geometry and thermodynamics \cite{Xiao:2021zly}.  


Analyzing the motion of test particles in the vicinity of BHs provides vital information about the quantum nature of the underlying geometry around the BH. The quasi-periodic oscillation (QPO), observed in X-ray binary systems, has proven to be an important tool for probing the physics of accretion in the strong-field regime \cite{Stella_1998,PhysRevLett.82.17}. QPOs can be associated with geodesic and epicyclic motion of matter in the strong gravitational field around the compact object, with their frequencies set by the fundamental orbital and epicyclic frequencies of the space-time, or by combinations and resonances thereof. Various theoretical models have been proposed to explain the QPOs, including the relativistic precession (RP) model, the warped disk (WD) model, epicyclic resonance (ER) model, and parametric resonance (PR) models, etc., \cite{Stella_1998,PhysRevLett.82.17,Stella_1999,10.1063/1.3149456,Abramowicz_2006,10.1093/pasj/56.3.553,Torok_2010,Kotrlová,Xamidov_2025}. These QPO models have  been used to probe the relativistic motion of particles near the compact objects. Accordingly, the QPO observations have been used to constrain the parameters of different modified BH geometries \cite{Banerjee_2022,Bambi_2015,PhysRevD.104.064043,Wang_2022}.

Since quantum gravitational corrections are expected to dominate near the horizon, where the high-frequency QPO originates, observational QPO data have recently emerged as a natural probe of quantum corrected geometries. In particular, twin-peak QPO data from X-ray binaries have been used to constrain the deformation parameters of various quantum corrected BHs and their rotating counterparts \cite{Jusufi:2022qpo,Murodov:2026ks,Donmez:2025qcbh}, quantum corrected BHs based on loop quantum gravity \cite{Liu_2023,Khodagholizadeh:2024lqg,AlBadawi:2025qpo,Xamidov_2026,Ahmed:2026qcrn,Errehymy:2026qos,Sui:2026qpo}, quantum improved and regular BHs in asymptotically safe gravity \cite{Molla:2024qicbh,Mustafa:2025asg,Donmez:2026asg}, and BHs in non-commutative space-times \cite{Rayimbaev:2022hnp,Mustafa:2024cfe,Panja,Shermatov:2026shv}. In parallel, the epicyclic frequencies and twin-peak QPOs of BHs in non-local theories of gravity have been analyzed, showing that the non-local corrections shift the ISCO and the epicyclic frequencies, and the QPO data have been used to bound the non-local parameter \cite{Sui:2026nlg}. 


Although the deviations from classical geodesics, quantum corrections to the ISCO, photon sphere, and shadow of BH geometries derived from the EFT of quantum gravity have been explored in \cite{Wang:2025eft,Zhang:2026ujb}, the QPO phenomenology of quantum corrected BH arising from the non-local terms of the EFT of quantum gravity \cite{Xiao:2021zly}, and the observational constraints that twin-peak QPO data place on the associated Wilson coefficient of the effective action have not yet been investigated. This motivates us to investigate the QPOs associated with quantum corrected BHs developed in \cite{Xiao:2021zly}. We systematically investigate this by constructing the geodesic equation in this background geometry and obtaining the corresponding effective potential and ISCO. Our study reveals that the sign of the Wilson coefficient plays a crucial role in enhancing and reducing the ISCO and stability of circular orbits. Using the derived epicyclic frequencies, we construct theoretical QPO models based on relativistic precession (RP), warped disk (WD), and epicyclic resonance (ER). Upon performing a comprehensive Bayesian MCMC analysis using the twin-peak QPO data of seven sources, GRO J1655-40, XTE J1550-564, XTE J1859+226, GRS 1915+105, H1743-322, M82 X-1, and Sgr A*, we constrain the quantum parameter. Further, we evaluate the quantum correction parameter on the thermal properties of the accretion disk, specifically its energy flux and luminosity, to understand the dynamical and radiative characterization of the quantum corrected BH geometry.

The organization of this paper is as follows. Geodesic equations for the motion of the particles around the quantum corrected Schwarzschild BH have been formulated and analyzed in Sec.(\ref{SEC-Geod}). Following the geodesic structure, the effective potential and ISCO radius have been obtained, and the impact of quantum corrections has been investigated thoroughly in Sec.(\ref{SEC-ISCO}). Sec.(\ref{SEC-QPOS}) focuses on computing the fundamental QPO frequencies for massive particles in the vicinity of the quantum corrected BH. Further, harmonic oscillations and fundamental frequencies have been obtained. Using observational data from QPO X-ray binaries, an MCMC analysis is presented in Sec.(\ref{SEC-QPOS-2}). This analysis constrains the parameters of the quantum corrected BH, including the best-fit values. We examine the energy flux and radiative properties of the accretion disk near the BH under consideration in Sec.(\ref{SEC-ACC-Disc}). A summary of the results and concluding remarks have been presented in Sec.(\ref{SEC-CONC}).


\section{Geodesics in quantum corrected space-time} \label{SEC-Geod}

We consider the quantum corrected Schwarzschild BH solution \cite{Xiao:2021zly} obtained within the framework of the EFT of quantum gravity. Upon integrating out the quantum fluctuations of matter and gravitons from the action at 1-loop level, one obtains an effective action of quantum gravity containing non-local terms, which in turn introduces the quantum corrections to the standard Schwarzschild BH solution. The explicit form of this quantum corrected BH solution is obtained as
\be
ds^2 = -f(r) dt^2 + \frac{1}{g(r)} dr^2 + h(r) d\Omega^2, \label{QCBH-1}
\ee
where
\begin{equation}\label{QCBH-2}
\begin{split}
  f(r) = &1 - \frac{2M}{r} -\gamma\left(\frac{512\pi M}{3r^3} - \frac{256\pi M^2}{r^4} \right) ,\\
  g(r) = &1 - \frac{2M}{r} -\gamma\left(\frac{256\pi M}{r^3} - \frac{1280\pi M^2}{3r^4} \right) ,\\
  h(r) =& r^2 ~.
  \end{split}
\end{equation}
Here $\gamma$ is one of the non-local Wilson coefficients of the effective action of quantum gravity \cite{Xiao:2021zly}, which introduces the quantum gravitational corrections to the standard Schwarzschild BH solution. Consequently, this $\gamma$ deforms the metric functions $f(r)$ and $g(r)$, and gives rise to $1/r^3$ and $1/r^4$ terms in the modified metric. However, these two correction terms have opposite signs, and consequently, the $1/r^3$ term dominates at intermediate radii, and the $1/r^4$ term dominates at extremely small radii. As a result, the sign of these correction terms relative to the sign of $\gamma$ determines whether the quantum correction strengthens or weakens the effective gravitational attraction. It is worth mentioning that such $1/r^3$ and $1/r^4$ terms are also shown to appear as quantum corrections to standard BH geometry upon considering the $\kappa$-deformed and loop quantum corrected BHs \cite{Kumara:2026uwi,Wang:2024jtp}. Interestingly, BH thermodynamic studies associated with the above metric show that these modifications introduce logarithmic corrections (proportional to $\gamma$) to the Bekenstein-Hawking entropy. Furthermore, note that the value of this $\gamma$ is fixed by the low-energy particle spectrum, where the Standard-Model-like spectrum gives $\gamma>0$, and a vector-dominated spectrum gives $\gamma < 0$ \cite{Xiao:2021zly}. In this study, we explore how this $\gamma$ affects the geodesics of particles moving around this BH, and the associated QPOs.

Employing the standard Lagrangian formulation, we derive the geodesic equation for test particles moving in the background of this quantum corrected BH and investigate how the quantum corrections affect their trajectories. Thus, the Lagrangian for this test particle is given by
\begin{equation}\label{lagran}
   \mathcal{L} = \frac{1}{2} {g}_{\mu \nu}\dot{x}^{\mu}\dot{x}^{\nu} 
\end{equation}
where $``\cdot{}"$ denotes the derivative with respect to the affine parameter $\lambda$. The Euler-Lagrange equation for Eq.(\ref{lagran}) gives the standard expression for the geodesic equation
\begin{equation}\label{geod1}
 \ddot{x}^{\mu}  +  {\Gamma}^{\mu}_{\rho \sigma}\dot{x}^{\rho}\dot{x}^{\sigma}= 0,
\end{equation}
Now, substituting the explicit form of this metric (i.e., Eq.(\ref{QCBH-1}) and Eq.(\ref{QCBH-2})) into Eq.(\ref{geod1}), we obtain the components of the geodesic equation of a particle moving around these quantum corrected BHs as  

\begin{widetext}
\begin{equation}\label{system}
\begin{split}
&\frac{d^2t}{d \tau^2} + \frac{6 M \mathcal{A}}{r\mathcal{B}} \frac{dt}{d \tau}\frac{dr}{d \tau} = 0,\\
&\frac{d^2r}{d \tau^2} +\frac{M \mathcal{A} \mathcal{C}}{3 r^{9}}\left(\frac{dt}{d \tau} \right)^2 - \frac{M \mathcal{D} }{r \mathcal{C}}\left(\frac{dr}{d \tau}\right)^2 + \frac{\mathcal{C}}{3r^{3}}\left(\frac{d\theta}{d \tau}\right)^2
+ \frac{\mathcal{C} \sin^{2}\theta}{3r^{3}}\left(\frac{d\phi}{d \tau}\right)^2 = 0,\\
&\frac{d^2\theta}{d \tau^2} +\frac{2}{ r}\frac{dr}{d \tau}\frac{d\theta}{d \tau} - \sin\theta\cos\theta\left(\frac{d\theta}{d \tau} \right)^2 = 0,\\
&\frac{d^2\phi}{d \tau^2} + \frac{2}{r}\frac{dr}{d \tau}\frac{d\phi}{d \tau} + 2\cot\theta\frac{d\theta}{d \tau}\frac{d\phi}{d \tau} = 0,\\
\textnormal{where}\\
&\mathcal{A}(r) = 256 \pi \gamma (2M - r) - r^3, \\
&\mathcal{B}(r) = 256 \pi M \gamma (-3M + 2r) + 6 M r^3 - 3 r^4 \\
&\mathcal{C}(r) = 256\pi M\gamma (-5M + 3r) + 6Mr^3 - 3r^4 \\
&\mathcal{D}(r) = 128\pi\gamma (20M - 9r) - 3r^3 ~.
\end{split}
\end{equation}
\end{widetext}

\begin{figure*}[ht!]
\centering
 \includegraphics[width=0.65\linewidth]{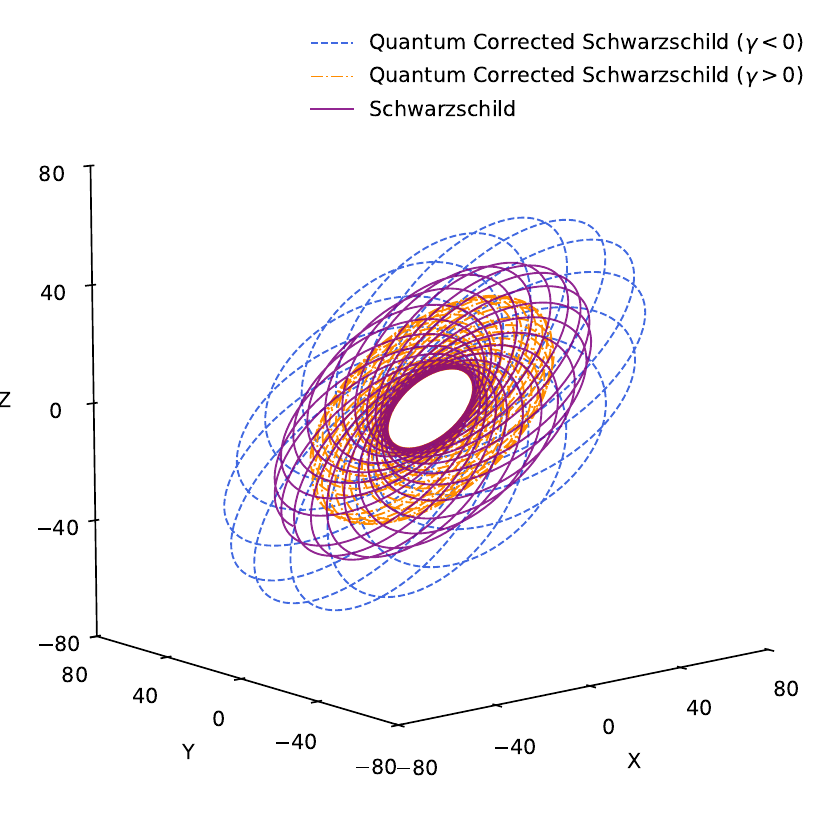}
\caption{Geodesic motion of a massive test particle around the quantum corrected BH. The solid purple line, and orange and blue dashed lines represent the time-like geodesics of classical and quantum corrected Schwarzschild BHs, respectively.}
\label{fig1}
\end{figure*}

Fig.(\ref{fig1}) illustrates the time-like geodesic trajectories of a massive test particle moving around the quantum corrected BH, obtained by numerically solving the system of equations in Eq.(\ref{system}). The solid line represents the time-like geodesics of the standard Schwarzschild BH, while the dashed orange and blue lines represent the time-like geodesics of the positive ($\gamma>0$) and negative ($\gamma<0$) quantum corrected Schwarzschild BH, respectively. The deviations from the classical Schwarzschild geodesic increase at smaller radii, where the $1/r^3$ and $1/r^4$ corrections become dominant. Additionally, the sign of the quantum correction parameter plays a crucial role in determining particle trajectories, and consequently it affects the stability of circular orbits.

\section{Effective potential and ISCO} \label{SEC-ISCO}

In order to characterize the features of orbital motion, such as the stability of circular orbits and the location of the ISCO, we derive the effective potential $V_{eff}$ that governs the motion of test particles on geodesics of the quantum corrected BH. Substituting Eq.(\ref{QCBH-2}) in Eq.(\ref{lagran}), we obtain the explicit form of Lagrangian as
\begin{equation}\label{lagran-1}
     \mathcal{L}=\frac{1}{2}\left(-f(r)\dot{t}^2 + \frac{\dot{r}^2}{g(r)} + h(r)\dot{\theta}^2 + h(r)\sin^2\theta\dot{\phi}^2\right) .
\end{equation}
From the conjugate momenta, we obtain the two conserved quantities associated with the Killing symmetries of the above described space-time as
\begin{equation}\label{cons}
\begin{split}
 p_t &= -f(r)\dot{t}\equiv-E,\\
 p_{\phi} &= h(r)\sin^2\theta\dot{\phi}\equiv L,
\end{split} 
\end{equation}
where $E$ and $L$ are the energy and angular momentum of a test particle  moving in the background of a quantum corrected BH. Using these constants of motion (i.e., Eq.(\ref{cons})), and the normalisation condition $g_{\mu\nu}\dot{x}^{\mu}\dot{x}^{\nu}=-1$, we get
\begin{equation}\label{radial}
\frac{\dot{r}^2}{g(r)} + h(r)\dot{\theta}^2 =\frac{E^2}{f(r)}-\left(1+\frac{L^2}{h(r)\sin^2\theta}\right) .
\end{equation}
From the above equation of motion, the general form of the effective potential for time-like geodesics is obtained as
\begin{equation}\label{veff1}
    V_{eff}(r,\theta)=f(r)\left(1+\frac{L^2}{h(r)\sin^2\theta}\right).
\end{equation}
Note that we obtain the expressions for the radial equation of motion and the corresponding effective potential in the equatorial plane by setting $\theta=\frac{\pi}{2}$, and using Eq.(\ref{QCBH-2}) in Eq.(\ref{veff1}), we get the quantum corrected effective potential in the equatorial plane as
\begin{widetext}
\begin{equation}\label{veff2}
  V_{eff}(r)=\left(1 - \frac{2M}{r} -\gamma\left(\frac{512\pi M}{3r^3} - \frac{256\pi M^2}{r^4} \right) \right) \left(1+\frac{L^2}{r^2}\right) .
\end{equation}
\end{widetext}

\begin{figure*}[ht!]
\centering
\includegraphics[width=1.0\linewidth]{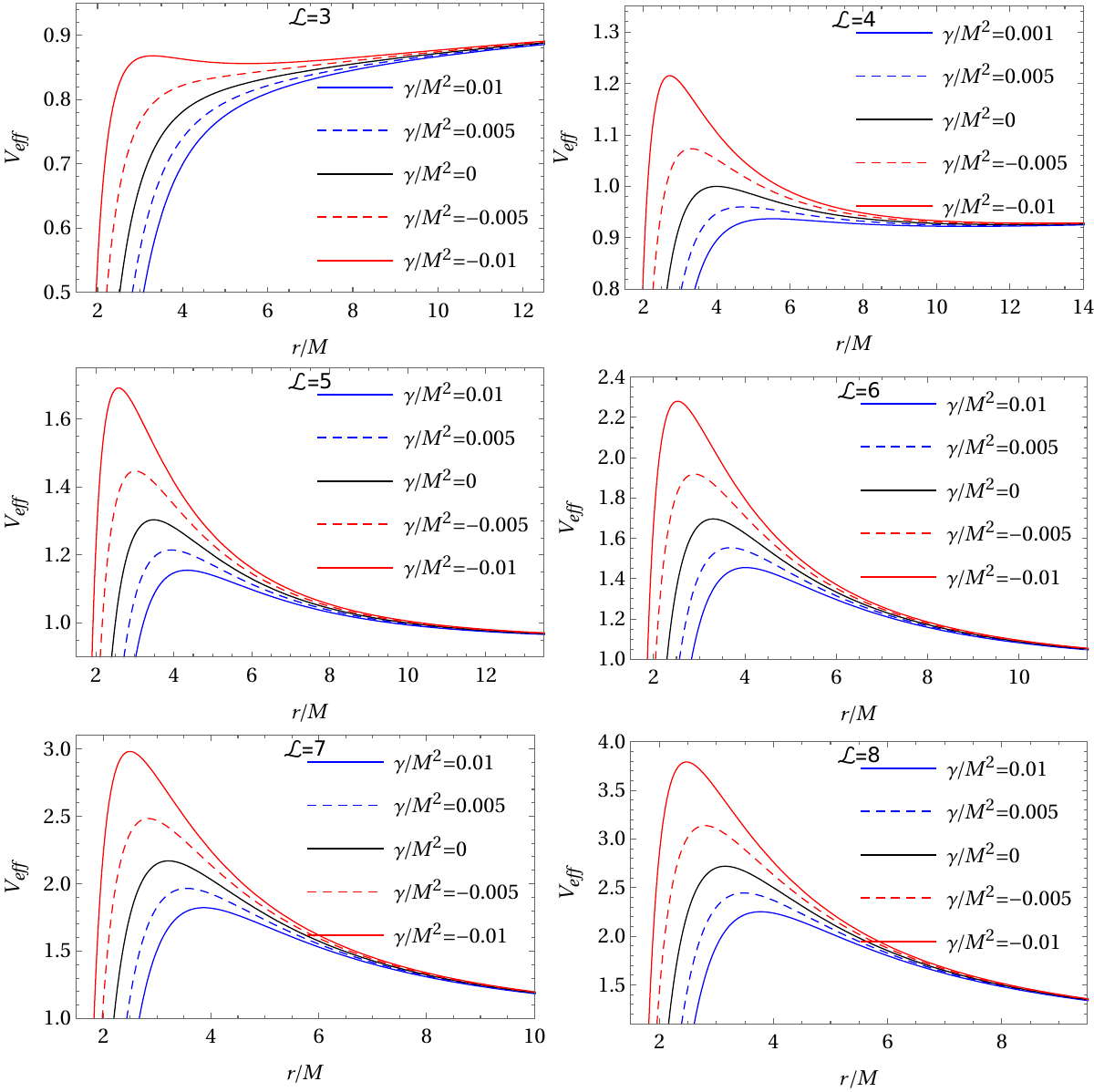}
\caption{ Plot of $V_{eff}$ against $r$ in equatorial plane $\theta=\frac{\pi}{2}$ for various values of $\gamma$ and $\mathcal{L}$ (where $\mathcal{L}=L/M)$}\label{plotVeff}
\end{figure*}

Fig.(\ref{plotVeff}) shows the effective potential as a function of radial distance in the equatorial plane for various values of $\gamma$ and $L$. Each curve in these figures shows how the effective potential responds to both the quantum corrections and the centrifugal barrier. For $\gamma>0$ at fixed $L$, the potential well becomes deeper, and the local minima are pushed outward. For $\gamma<0$ at fixed $L$, the potential well becomes shallower, and the local minima are pushed inward. Similarly, the behavior of $V_{eff}$ also depends on the angular momentum, as shown in Fig.(\ref{plotVeff}). As $L$ increases, the centrifugal barrier increases due to the $L^2/h(r)$ term of Eq.(\ref{veff1}), and it pushes the minimum of $V_{eff}$ to larger radii. For sufficiently large $L$, the centrifugal barrier is dominant at smaller radii, so that the potential well is far away from the BH and is clearly separated from the horizon, giving rise to the standard picture of stable circular orbits well outside the ISCO. As $L$ decreases significantly, the centrifugal barrier is lowered, and the potential well becomes shallower and moves towards smaller radii. Below the critical value of $L$ (i.e., $L<5$), the centrifugal term becomes extremely small so that one cannot observe a local minimum, and hence the stable circular orbit does not exist in this regime. Note that all these quantum corrections and the centrifugal terms vanish, and $V_{eff}\to1$ as $r\to\infty$, where we obtain asymptotically flat behavior.

\subsection{Circular Orbits}

The circular geodesics of the test particle can be calculated from conditions $V_{eff}= 0 $ and $V'_{eff} = 0$ (where $\prime$ denotes the derivative with respect to the radial coordinate $r$). Thus applying these conditions in Eq.(\ref{veff1}), and using the explicit form of the metric from Eq.(\ref{QCBH-2}), we get the final expression for the total energy $E$ and the angular momentum $L$ as
\begin{equation}
E= \sqrt{\frac{\left(3 r^3 (r-2 M)+256 \pi  \gamma  M (3 M-2 r)\right)^2}{9 r^7 (r-3 M)+768 \pi  \gamma  M r^4 (9 M-5 r)}}, \label{energy}
\end{equation}
and
\begin{equation}
    L= \sqrt{\frac{3M r^2 \left(r^3+256 \pi  \gamma  (r-2 M)\right)}{3 r^3 (r-3 M)+256 \pi  \gamma  M (9 M-5 r)}}.  \label{angular}
\end{equation}
respectively.
\begin{figure*}[ht!]
\centering
  \includegraphics[width=0.47\linewidth]{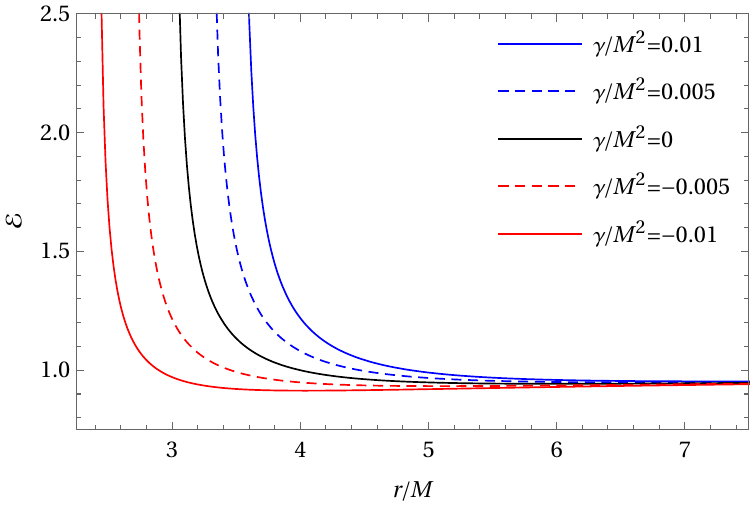}
   \includegraphics[width=0.47\linewidth]{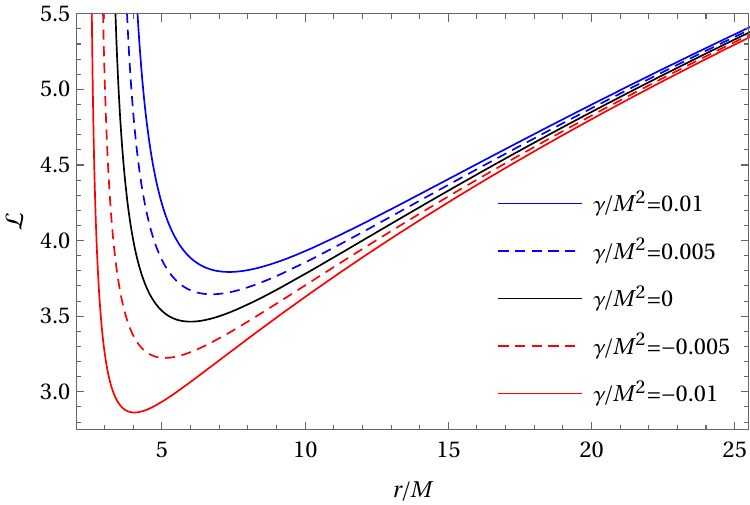}
   \caption{Variation of $E$ and $L$ against $r$ in equatorial plane for varying values of $\gamma$ (where $\mathcal{E}=E/M$ and $\mathcal{L}=L/M$)}\label{plot-e-l}
\end{figure*}
Fig.(\ref{plot-e-l}) shows the variation of energy and angular momentum for test particles in circular orbits as a function of radial distance in the equatorial plane for varying values of $\gamma$. Each curve exhibits a minimum, and the radius at which this minimum occurs marks the ISCO, where the minimum values $E$ and $L$ give $E_{\text{ISCO}}$ and $L_{\text{ISCO}}$, respectively. For $\gamma>0$, the minima of both $E$ and $L$ occur at larger radii and at higher values compared to the standard Schwarzschild case, indicating that stable circular orbits are displaced outward, and as a result one requires more energy and angular momentum to hold them in the circular orbit. For $\gamma<0$, the minima of $E$ and $L$ shift to smaller radii and lower values, such that the stable circular orbits move inwards, and then one requires less energy and angular momentum to hold them in the circular orbit. These energy and angular-momentum curves show how the quantum-correction parameter affects orbital dynamics.

\subsection{Innermost stable circular orbit}

The analysis of the ISCO is necessary to understand the dynamics of test particles moving around the above BH. In order to investigate this, we first obtain the radius of the innermost stable circular orbit $r_{\text{ISCO}}$, which defines the smallest radius of the stable circular orbit. From conditions $V'_{eff}=0,~~V''_{eff}=0$, and Eq.(\ref{veff1}), we get $r_{\text{ISCO}}$ for the circular orbits as
\begin{equation}\label{risco1}
    r_{\text{ISCO}} = 6M + \frac{1376\pi\gamma}{27M} .
\end{equation}
The correction term is inversely proportional to the mass of the BH $M$, in comparison to the linear dependence of $r_{\text{ISCO}}$ on $M$ for the classical Schwarzschild BH (where $r_{\text{ISCO}}=6M$, when the quantum corrections vanish). For $\gamma>0$, we find $r_{\text{ISCO}}>6M$ and the ISCO is pushed outwards to larger radii. Similarly, for $\gamma<0$, we find $r_{\text{ISCO}}<6M$, and as a result, the ISCO is displaced inward to smaller radii. Thus, Fig.(\ref{plot-e-l}) is consistent with the ISCO displacement of Eq.(\ref{risco1}). As a result, $E_{\text{ISCO}}$ is higher for $\gamma>0$, and therefore less energy is released as the particle spirals in, and accretion is less efficient. But $E_{\text{ISCO}}$ is lower for $\gamma<0$, so more energy is released, and accretion is more efficient.

Unlike the quantum corrected BH models discussed in \cite{Jusufi:2022qpo,Murodov:2026ks,Donmez:2025qcbh}, the deformation parameter $\gamma$ is not a free phenomenological quantity. Moreover, here the non-locality is not introduced by hand at the classical level, unlike \cite{Sui:2026nlg} where non-locality is introduced in the action through the factor $\mathcal{A}(\Box)=e^{-\alpha\sqrt{\Box}/2}$, but arises upon integrating out the quantum fluctuations at one loop. Hence, both the magnitude and the sign of $\gamma$, and the competing corrections $1/r^3$ and $1/r^4$ can either strengthen or weaken the effective gravitational attraction near the ISCO. In this regard, QPO observations therefore offer a direct way to test this EFT prediction in the strong-field regime.


\section{Quasi periodic Oscillations} \label{SEC-QPOS}

We analyze the effects of the $\gamma$ parameter on the fundamental frequencies of the test particle orbiting around the quantum corrected BH by calculating the orbital, radial, and vertical frequencies associated with the oscillations
around the stable circular orbits. Further, we extend this analysis to explore QPOs, which are regarded as among the most physically relevant quantities for characterizing astrophysical systems. Using these fundamental frequencies, we define the twin-peak frequencies for three different QPO models.


\subsection{Fundamental frequencies}\label{fund}

The orbital (Keplerian) frequency of a test particle orbiting around a BH in an equatorial plane is defined as $\Omega_{\phi}=\frac{d\phi}{dt}$, and can be rewritten using Eq.(\ref{cons}) as $\Omega_{\phi}^2=\frac{f'(r)}{h'(r)}$. Substituting Eq.(\ref{QCBH-2}), we get the orbital frequency of a test particle orbiting around a quantum corrected BH as
\be
\Omega_{\phi} = \sqrt{\frac{M}{r^3} + \gamma\left(\frac{256\pi M}{r^5} - \frac{512\pi M^2}{r^6}\right)} .\label{ang-vel}
\ee
Now we determine the radial and vertical frequencies associated with the oscillations around the stable circular orbits. When the test particle is slightly perturbed from the stable circular orbit, it undergoes harmonic oscillations along the radial, and vertical directions, giving rise to radial \(\nu_r\) and vertical \(\nu_\theta\) epicyclic frequencies, respectively. Expanding the effective potential up to second order around the circular orbit, we derive the harmonic oscillator equations for the radial and vertical displacements and obtain explicit expressions for the epicyclic frequencies. 

In order to proceed with this analysis, we first obtain the separate equations of motion for $r$  and $\theta$, respectively. As mentioned earlier, the radial equation can be obtained in the equatorial plane (setting $\theta=\frac{\pi}{2}$). Simultaneously the $\theta$ equation can be obtained for a fixed $r$ value (say $r_0$, where $\dot{r}=0$). Using these conditions in Eq.(\ref{radial}), we get separate equations of motion for $r$ and $\theta$ as
\begin{equation}\label{radial-1}
\begin{split}
\dot{r}^2 &=\frac{g(r)}{f(r)}\left(E-V_{eff}(r)\right),\\
\dot{\theta}^2 &= \frac{1}{h(r_0)f(r_0)}\left(E-V_{eff}(r_0,\theta)\right).
\end{split}
\end{equation}
Now we perturb the circular orbit along radial and vertical directions as $r(\lambda)=r_0+\delta r(\lambda)$ and $\theta(\lambda)=\theta_0+\delta \theta(\lambda)$ (where $\theta_0=\frac{\pi}{2}$), and using it in Eq.(\ref{radial-1}), and expanding $V_{eff}(r,\theta)$ in RHS, up to second order in $\delta r$ and $\delta\theta$, we arrive at the harmonic oscillator equation for perturbations $\delta r$ and $\delta\theta$ as
\begin{equation}\label{sho}
\begin{split}
    \frac{d^2(\delta{r})}{dt^2} +\Omega_r\delta r & =0,\\
    \frac{d^2(\delta{\theta})}{dt^2} +\Omega_{\theta}\delta \theta &=0,
\end{split}    
\end{equation}
where $\Omega_r$ and $\Omega_{\theta}$ are the angular frequencies whose explicit form is obtained in terms of $V_{eff}$ as
\begin{equation}\label{freq1}
\begin{split}
    \Omega_r &= \sqrt{\frac{f^2(r)g(r)}{2E^2}\frac{\partial^2V_{eff}}{\partial r^2}\bigg|_{r_0}},\\
    \Omega_{\theta} &= \sqrt{\frac{f(r)}{2E^2h(r)}\frac{\partial^2V_{eff}}{\partial \theta^2}\bigg|_{\frac{\pi}{2}}} .
\end{split}    
\end{equation} 
The vertical frequency $\Omega_{\theta}$ obtained in Eq.(\ref{freq1}) can also be re-written using Eq.(\ref{veff1}) as
\begin{equation}\label{omega-theta}
    \Omega_{\theta}=\sqrt{\frac{f'(r)}{h'(r)}} .
\end{equation}
Since the metric obtained in Eq.(\ref{QCBH-1})-Eq.(\ref{QCBH-2}) is static and spherically symmetric, the spherical and vertical frequencies are identical, i.e., $\Omega_{\theta}=\Omega_{\phi}=\sqrt{\frac{f'(r)}{h'(r)}}$, and hence the explicit form of $\Omega_{\theta}$ is also given by Eq.(\ref{ang-vel}). Substituting the explicit form of $f(r)$, $g(r)$, $h(r)$, and $E$ from Eq.(\ref{QCBH-2}) and Eq.(\ref{energy}) into Eq.(\ref{freq1}), we obtain the explicit form of the radial frequency for the quantum corrected BH as

\begin{widetext}
{\small
\begin{equation}\label{omega-r}
\begin{split}
   \Omega_{r}=\sqrt{\frac{M \left(3 r^3 (2M-r)-256 \pi  \gamma  M (5 M-3 r)\right) \left(3 r^6 (6 M-r)+65536 \pi ^2 \gamma ^2 M \left(36 M^2-37 M r+10 r^2\right)-256 \pi  \gamma  r^3 \left(27 M^2-8 M r-3 r^2\right)\right)}{9 r^{13} (r-2 M)+768 \pi  \gamma  M r^{10} (3 M-2 r)}} .
\end{split}    
\end{equation}}
\end{widetext}


\begin{figure*}[ht!]
\centering
  \includegraphics[width=0.47\linewidth]{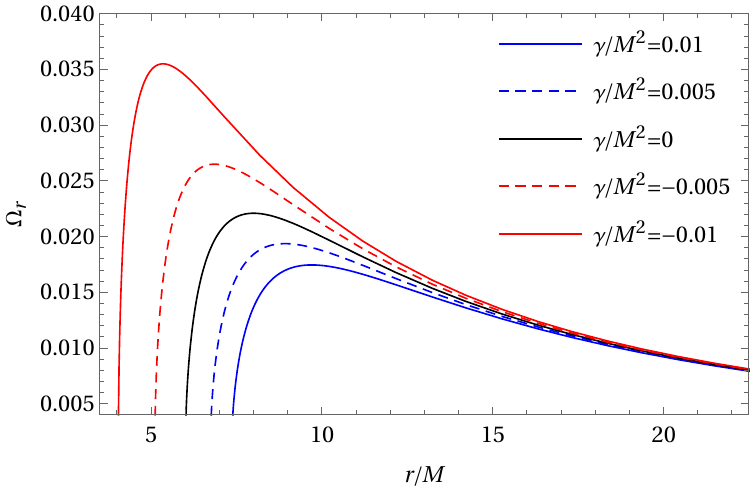}
    \includegraphics[width=0.47\linewidth]{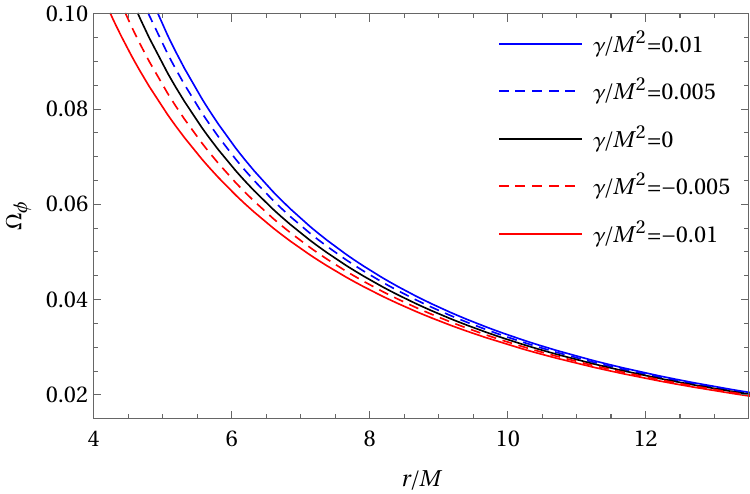}
   \caption{Plot of orbital frequency against the radial distance $r$ for varying values of $\gamma$}\label{plot-omega}
\end{figure*}

\begin{figure*}[ht!]
\centering
     \includegraphics[width=0.5\linewidth]{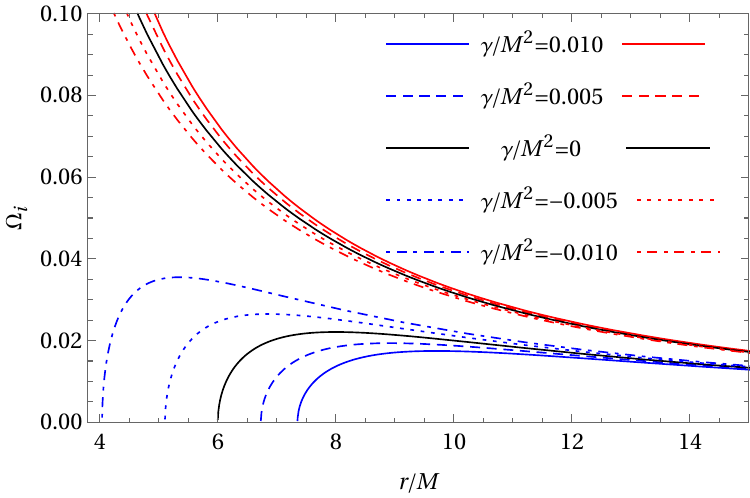}
   \caption{Plot of frequencies $\Omega_i$ (where $i=r,\phi$), against the radial distance $r$ for varying values of $\gamma$. Blue and red lines represent the quantum corrected $\Omega_r$ and $\Omega_{\phi}$, respectively. The black line represents the classical epicyclic frequencies.}\label{plot-omega2}
\end{figure*}

Fig.(\ref{plot-omega}) and Fig.(\ref{plot-omega2}) show how the quantum correction parameter $\gamma$ modifies the epicyclic frequencies. The radial epicyclic frequency $\Omega_r$ vanishes at the ISCO, rises to a maximum, and then decreases at large distances, as seen in the case of a classical Schwarzschild BH.  As $r_{\text{ISCO}}$ shifts outward to larger radii for $\gamma>0$, the peak of $\Omega_r$ also moves to larger radii, such that the amplitude of this is reduced. Conversely, $r_{\text{ISCO}}$ shifts inwards to smaller radii for $\gamma<0$, and as a result the peak of $\Omega_r$ shifts to smaller radii with larger amplitude. Here the orbital frequency $\Omega_{\phi}$ decreases monotonically along the radial distance $r$, such that it decreases rapidly when $\gamma>0$, and decreases slowly when $\gamma<0$, in comparison with the classical scenario. 

\subsection{QPO frequencies}\label{qpo-model}

The QPO is one of the most important observational signatures of compact astrophysical objects, such as accretion disks and neutron-star binaries. The QPO frequencies, associated with the quasi harmonic oscillations of compact accreting matter within the strong-field regimes, serve as high-precision probes of the space-time geometry. As a result, this facilitates us in constraining the $\gamma$ parameter by observing the QPO frequencies in the background of a quantum corrected BH. The QPOs observed in the X-ray emission from compact objects contain low-frequency (LF) as well as high-frequency (HF) QPOs, such that the HF QPOs are comparable to the orbital and epicyclic frequencies of matter in the innermost orbits of the accretion disk, where the strong-field effects are most dominant. Interestingly, these HF QPOs often appear in pairs (known as twin-peak QPOs): upper $\nu_U$ and lower $\nu_L$ frequencies. Various theoretical models have been proposed to examine these twin-peak HF QPOs. In this study, we adopt the following three QPO models.

\begin{itemize}

\item \textbf{Relativistic Precession (RP) model: }The observed twin-peak QPOs are assumed to arise from the epicyclic motion of the particles around the BH, such that the upper QPO frequency is identified with the orbital frequency and the lower QPO frequency with the periastron precession frequency \cite{Stella_1999,Stella_1998}, i.e.,
\begin{equation}\label{qpo-rp}
\begin{split}
    \nu_{U}&=\nu_{\phi},\\
    \nu_{L}&=\nu_{\phi}-\nu_r
\end{split}
\end{equation}

\item \textbf{Warped Disk (WD) model: }The observed twin-peak QPOs are assumed to arise from the oscillatory modes of a warped disk, where the upper and lower QPO frequencies are defined as \cite{Kato:2004vs,Kato:2008sr}
\begin{equation}\label{qpo-wd}
\begin{split}
    \nu_{U}&=2\nu_{\phi}-\nu_r,\\
    \nu_{L}&=2(\nu_{\phi}-\nu_r)
\end{split}
\end{equation}

\item \textbf{Epicylic Resonance (ER3) model: }The twin-peak QPOs are considered to arise due to the non-linear resonance between radial and epicyclic oscillations. Here, the upper and lower QPO frequencies are defined as \cite{Abramowicz:2001bi,Abramowicz:2003xy}
\begin{equation}\label{qpo-ep}
\begin{split}
    \nu_{U}&=\nu_{\phi}+\nu_r,\\
    \nu_{L}&=\nu_{\phi}
\end{split}
\end{equation}
\end{itemize}
In the above expressions, $\nu_r$ and $\nu_{\phi}$ are defined as $\nu_r=\frac{\Omega_r}{2\pi}$ and $\nu_{\phi}=\frac{\Omega_{\phi}}{2\pi}$, respectively. The explicit forms of $\nu_U$ and $\nu_L$ for these models are obtained using Eq.(\ref{ang-vel}) and Eq.(\ref{omega-r}). Note that RP and WD models require $\nu_r<\nu_{\phi}$, which is satisfied everywhere outside the ISCO, since $\nu_r$ vanishes at the ISCO and approaches $\nu_{\phi}$ only at large radii.


\section{Observational constraints} \label{SEC-QPOS-2}

Utilizing the explicit forms of the upper and lower frequencies of the three models associated with the QPO emanating from the accreting matter within the quantum corrected BH (discussed in Subsec.(\ref{qpo-model})), we implement a comprehensive Bayesian MCMC analysis using the twin-peak QPO data of several BH X-ray binaries, and constrain the parameters of a quantum corrected Schwarzschild BH. For this, we used twin-peak QPO data from seven sources: GRO J1655-40 \cite{Motta:2013wga}, XTE J1550-564 \cite{Remillard:2002cy,Orosz:2011ki}, XTE J1859+226 \cite{Motta:2022rku}, GRS 1915+105 \cite{Remillard:2006fc}, H1743-322 \cite{Ingram:2014ara}, M82 X-1 \cite{Pasham:2014ybe}, and Sgr A* \cite{Ghez:2008ms,Gillessen:2008qv}. The BH mass, twin-peak frequencies, $\nu_U$, and $\nu_L$, and their corresponding uncertainties, are listed in Table.(\ref{tab:values}). Note that we do not impose the ratio $\nu_U:\nu_L$ as a constraint in this analysis, although most of the observed ratios are close to $3:2$.


\begin{table*}[ht!]
\centering
\captionsetup{width=\textwidth}
\resizebox{\textwidth}{!}{%
\setlength{\tabcolsep}{4.5pt}%
\setlength{\extrarowheight}{8.5pt}%
\begin{tabular}{|c|c|c|c|c|c|c|c|}
\hline
& \bf GRO J1655-40 & \bf XTE J1550-564 & \bf XTE J1859+226 & \bf GRS 1915+105 & \bf H1743-322 & \bf M82 X-1 & \bf Sgr A* \\[0.2cm] \hline
$M(M_{\odot})$ & $5.4 \pm 0.3$ & $9.1 \pm 0.61$ & $7.85 \pm 0.46$ & $12.4\pm 2.0$ & $9.29\pm 1.0$ & $415 \pm 63$ & $(4.26\pm 0.76) \times 10^6$ \\[0.2cm] 
$\nu_U$(Hz) & $441 \pm 2$ & $276 \pm 3$ & $227.5\pm 2.1$ & $168 \pm 3$ & $240\pm 3$ & $5.07 \pm 0.06$ & $(1.45 \pm 0.16) \times 10^{-3}$ \\[0.2cm] 
$\nu_L$(Hz) & $298\pm 4$ & $184\pm 5$ & $128.6\pm 1.6$ & $113\pm 5$ & $165\pm 5$ & $3.32\pm 0.06$ & $(0.89 \pm 0.04)\times 10^{-3}$ \\[0.2cm] \hline
\end{tabular}%
}
\caption{Observational data of seven different QPO X-ray binary sources}
\label{tab:values}
\end{table*}

We employ the MCMC technique implemented in the \texttt{emcee} package \cite{Foreman-Mackey:2012any} to constrain the parameters of the quantum corrected Schwarzschild BH. Using the Bayes theorem, the posterior distribution for the model parameters is given by
\begin{equation}\label{posterior}
    \mathcal{P}(\Theta|\mathcal{D},\mathcal{M}) = \frac{\mathcal{L}(\mathcal{D}|\Theta,\mathcal{M})\,\pi(\Theta|\mathcal{M})}{P(\mathcal{D}|\mathcal{M})},
\end{equation}
where \(\pi(\Theta|\mathcal{M})\) and \(\mathcal{L}(\mathcal{D}|\Theta,\mathcal{M})\) denote the prior and likelihood distributions, respectively, for the given observational data set $\mathcal{D}$ and the model $\mathcal{M}$, with parameters $\Theta = (M, r/M,\gamma/M^2)$. Note that here the prior distribution $\pi(\Theta|\mathcal{M})$ encodes our assumptions about the parameters $\Theta$ before considering the data $\mathcal{D}$. 
\begin{table*}[ht!]
\centering
\setlength{\tabcolsep}{6pt}%
\setlength{\extrarowheight}{2pt}%
\begin{tabular}{|c|c|}
\hline
\textbf{Parameters} & \textbf{Prior Range} \\[0.2cm] \hline
$M(M_{\odot})$ & $\mathcal{N}(M_{\text{dyn}}, \sigma_M)$ \\[0.2cm]
$r/M$ & $\mathcal{N}(5.20,0.44)$ \\[0.2cm]
$\gamma/M^2$ & $\mathcal{U}[-0.01,0.01]$ \\[0.2cm] \hline
\end{tabular}
\caption{Prior ranges for the model parameters}
\label{tab:prior}
\end{table*}
Our MCMC analysis incorporates the data sets $\{\nu_U,\nu_L\}$, whose values are given in Table.(\ref{tab:values}). We proceed by calculating the logarithm of the likelihood $\mathcal{L}(\mathcal{D|}\Theta,\mathcal{M})$, using the $\chi^2$ definition, and we get
\begin{equation}
   \ln \mathcal{L}=-\frac{1}{2}\sum_i \left(\frac{\mathcal{D}_{i,\rm Obs} - \mathcal{D}_{i,\rm Model}}{\sigma_i}\right)^2 ,
\end{equation}
where \(\mathcal{D}_{i,\rm Obs}\) and \(\mathcal{D}_{i,\rm Model}\) denote the observed and theoretical data points, and \(\sigma_i\) corresponds to the statistical uncertainty. Note that here \(\mathcal{D}_{i,\rm Model}\) is calculated using the explicit form of $\nu_U$ and $\nu_L$ derived in Eq.(\ref{qpo-rp}), Eq.(\ref{qpo-wd}), and Eq.(\ref{qpo-ep}) corresponding to the three QPO models, and their chosen priors are given in Table.(\ref{tab:prior}). Similarly, the observational data points $\mathcal{D}_{i,\rm Obs}$ and their uncertainties $\sigma_i$ are extracted from Table.(\ref{tab:values}). Since each source provides only two frequencies while the model has three parameters, we require additional information to break the degeneracy between $M$, $r/M$ and $\gamma/M^2$. For the BH mass, we therefore adopt a Gaussian prior centered on the dynamical mass of each source (as given in Table (\ref{tab:values})), $M\sim\mathcal{N}(M_{\rm dyn},\sigma_{M})$, so that independent mass measurements are consistently included in our analysis. For the orbital radius, we adopt a Gaussian prior, common to all sources, as listed in Table (\ref{tab:prior}). For the quantum correction parameter, we adopt a uniform prior $\gamma/M^2\in\mathcal{U}(-0.01,\,0.01)$, so that neither sign of $\gamma$ is favored in the prior.


\begin{figure*}[ht!]
  \centering
  \begin{subfigure}{0.5\linewidth}
    \centering
    \includegraphics[width=\linewidth]{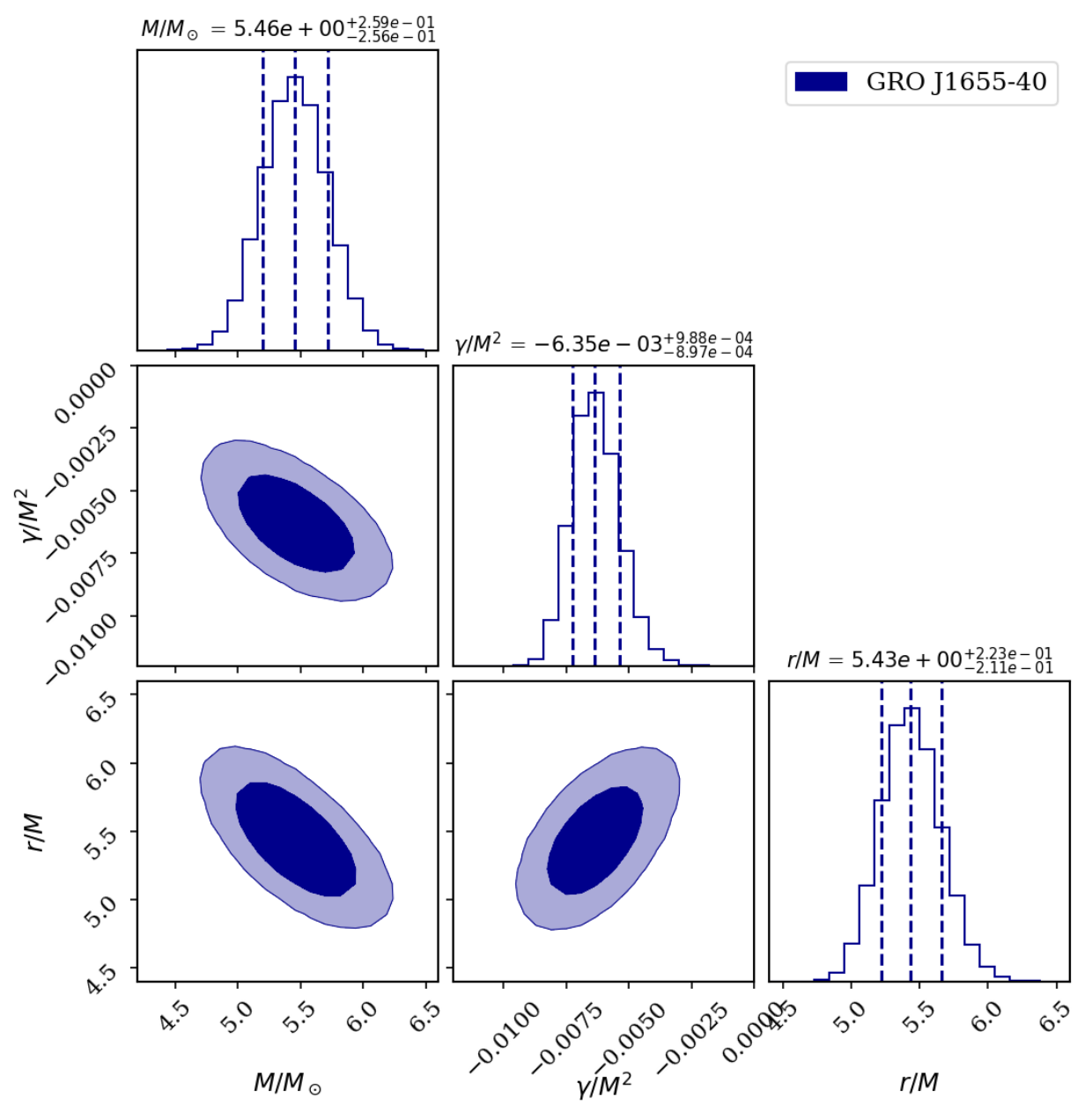}\label{fig:mcmc-rp-GRO}\caption{RP model}
  \end{subfigure}\hfill
  \begin{subfigure}{0.5\linewidth}
    \centering
    \includegraphics[width=\linewidth]{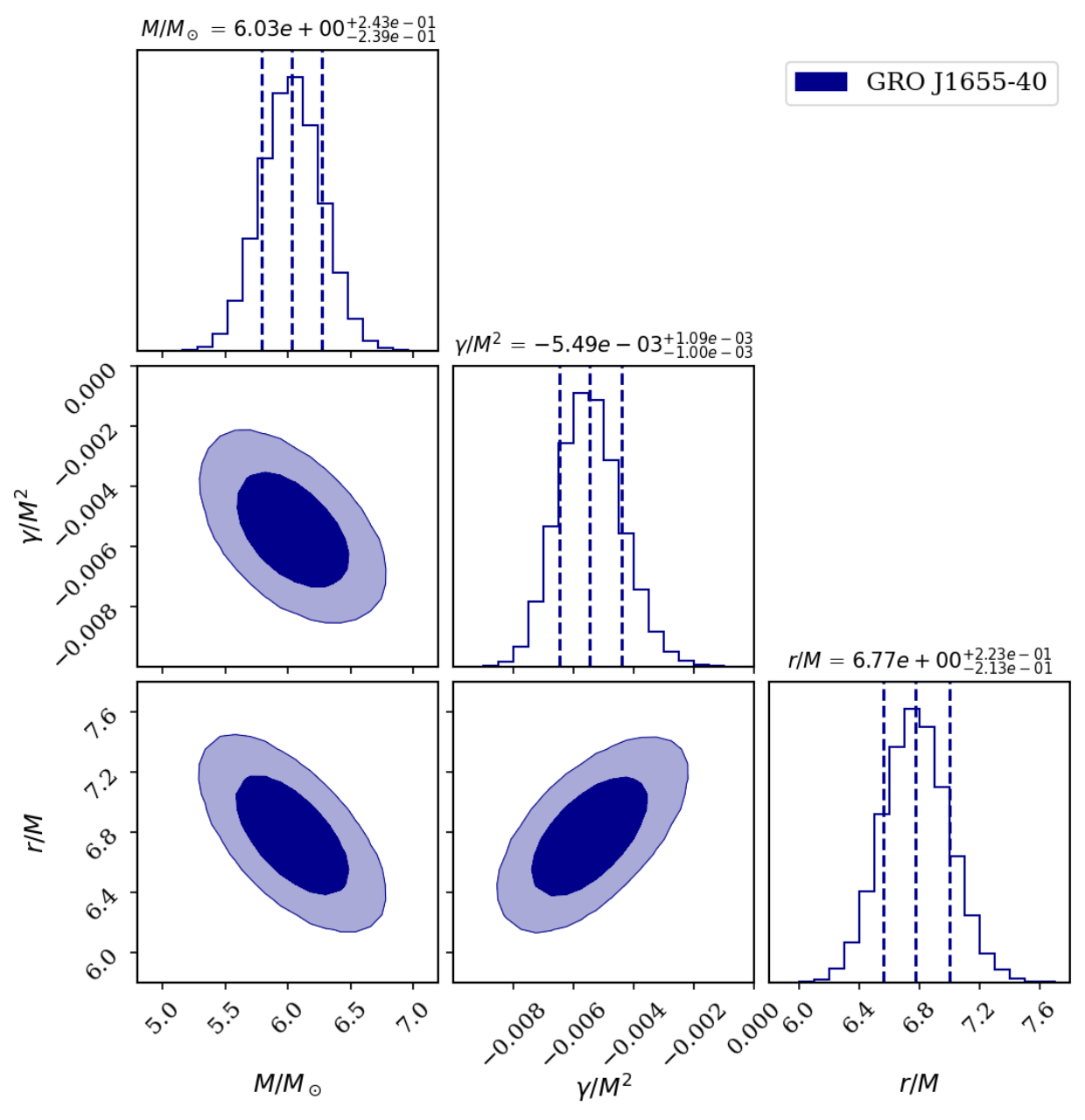}\label{fig:mcmc-wd-GRO}\caption{WD model}
  \end{subfigure}
  
  \vspace{1em}
  
  \begin{subfigure}{0.5\linewidth}
    \centering
    \includegraphics[width=\linewidth]{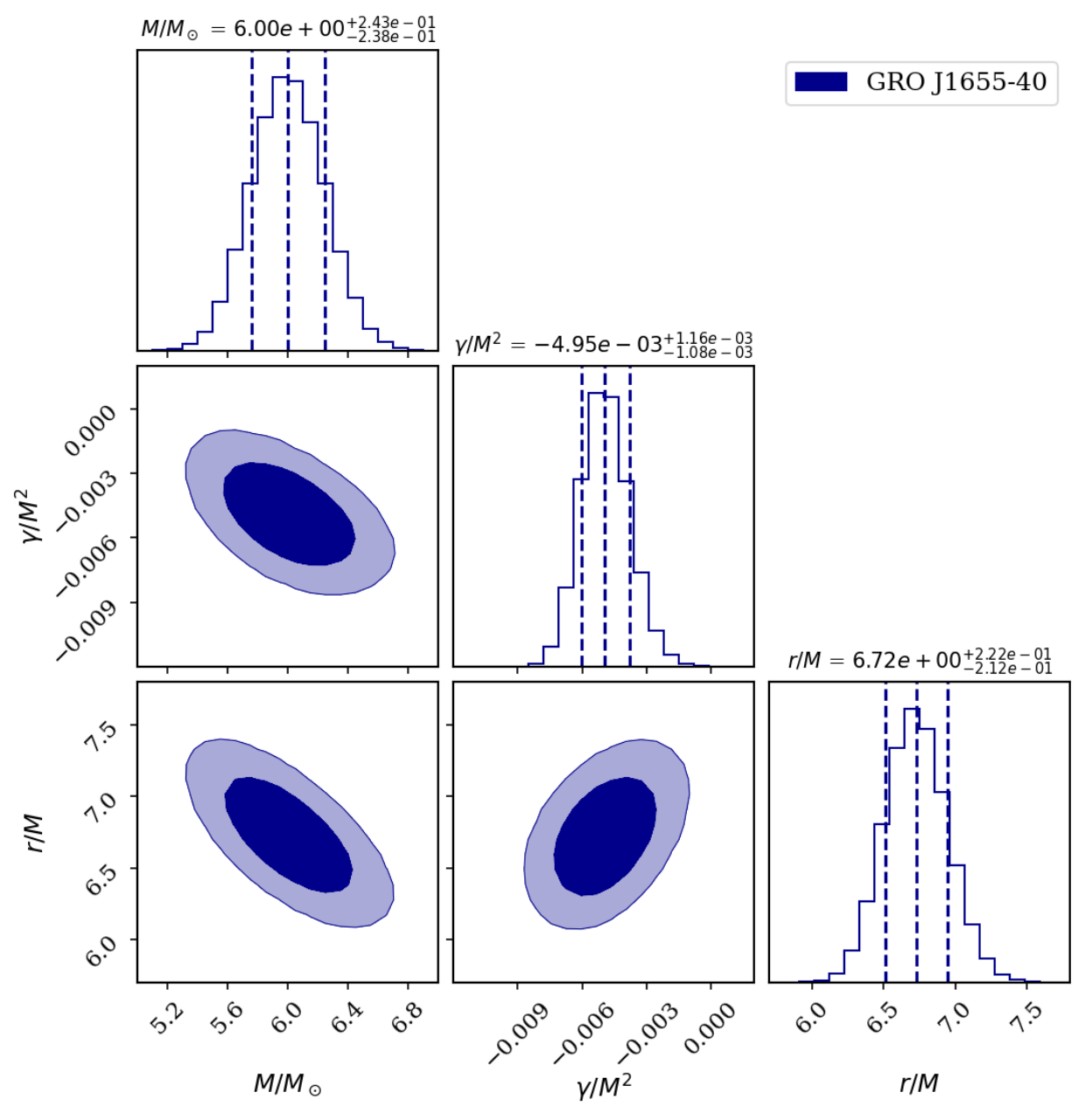}\label{fig:mcmc-er3-GRO}\caption{ER3 model}
  \end{subfigure}
  \caption{Posterior distribution on BH parameters obtained within (a) RP, (b) WD, and (c) ER3 models from QPO observations of GRO J1655-40}
  \label{fig:mcmc-GRO}
\end{figure*}

\begin{figure*}[ht!]
  \centering
  \begin{subfigure}{0.5\linewidth}
    \centering
    \includegraphics[width=\linewidth]{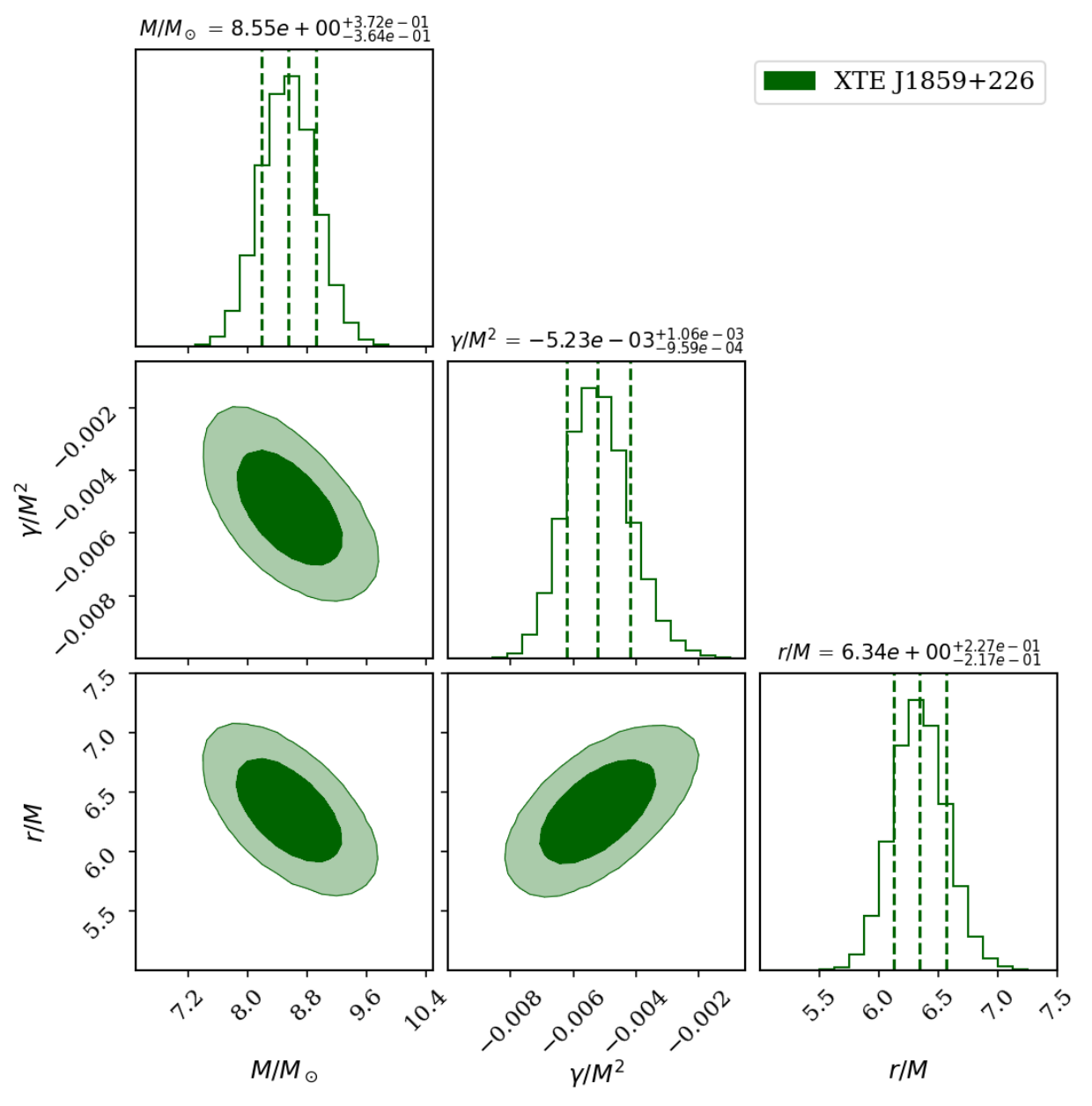}\label{fig:mcmc-rp-XTE1}\caption{RP model}
  \end{subfigure}\hfill
  \begin{subfigure}{0.5\linewidth}
    \centering
    \includegraphics[width=\linewidth]{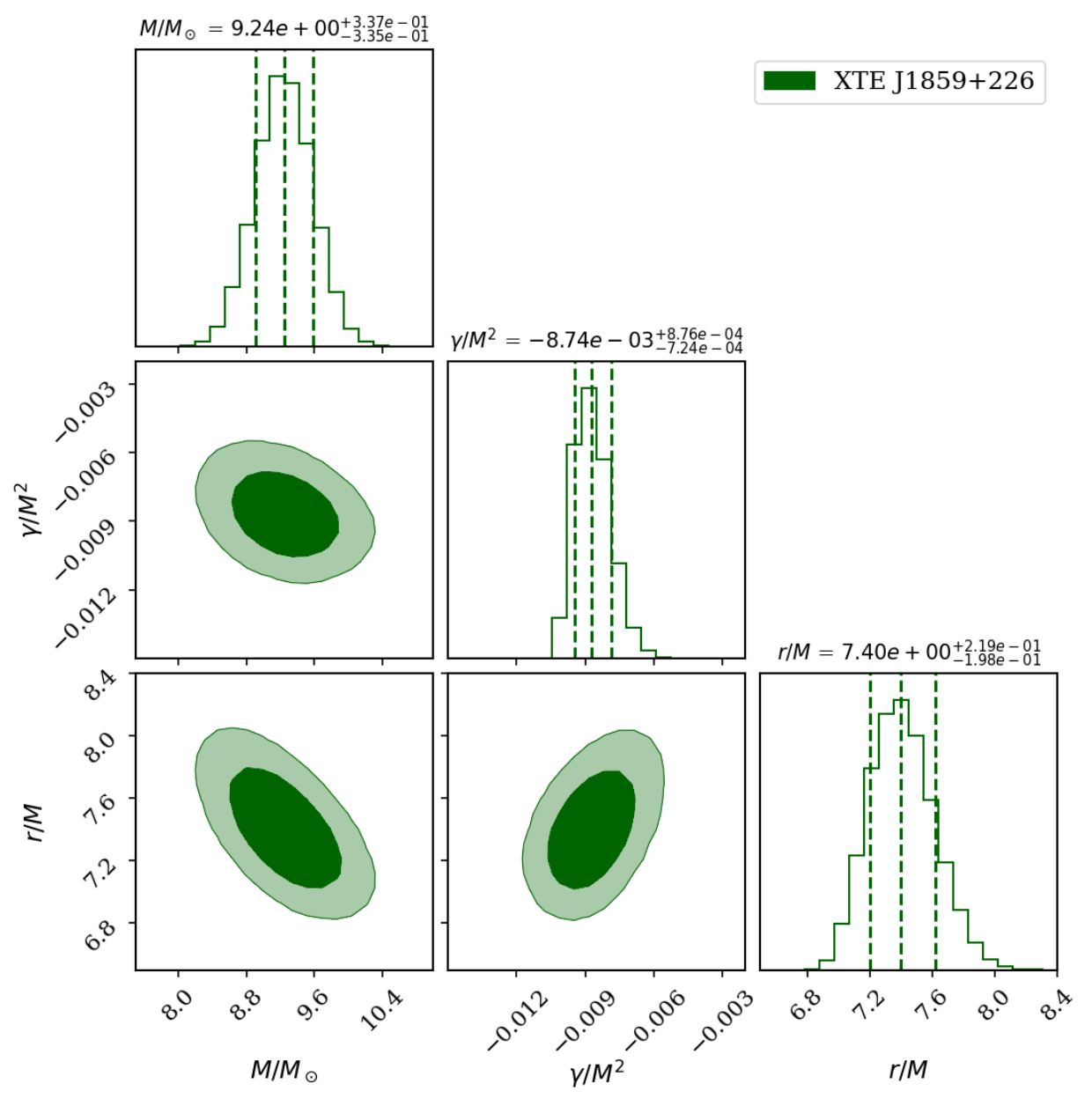}\label{fig:mcmc-wd-XTE1}\caption{WD model}
  \end{subfigure}
  
  \vspace{1em}
  
  \begin{subfigure}{0.5\linewidth}
    \centering
    \includegraphics[width=\linewidth]{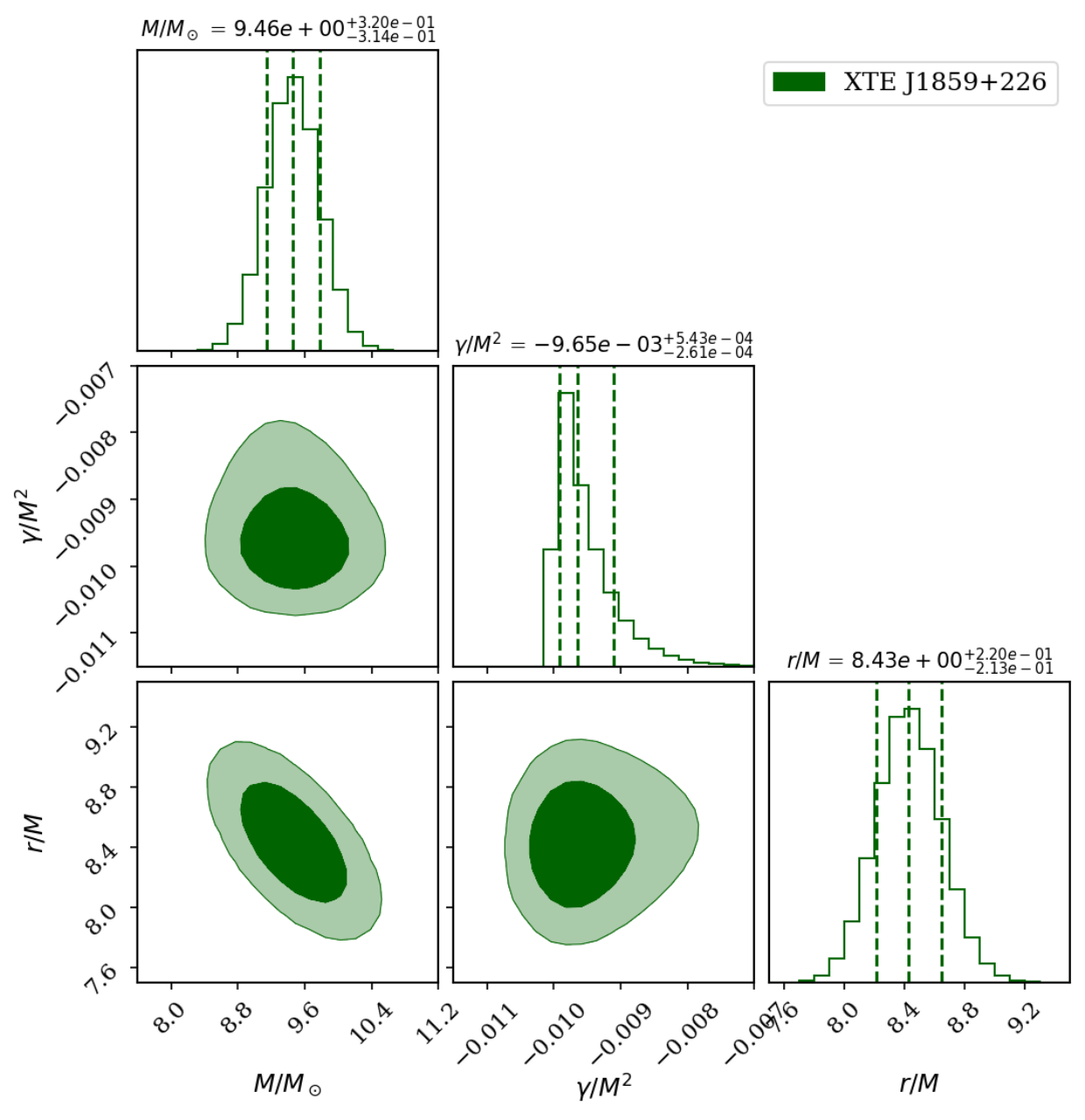}\label{fig:mcmc-er3-XTE1}\caption{ER3 model}
  \end{subfigure}
  \caption{Posterior distribution on BH parameters obtained within (a) RP, (b) WD, and (c) ER3 models from QPO observations of XTE J1859+226}
  \label{fig:mcmc-XTE1}
\end{figure*}

\begin{figure*}[ht!]
  \centering
  \begin{subfigure}{0.5\linewidth}
    \centering
    \includegraphics[width=\linewidth]{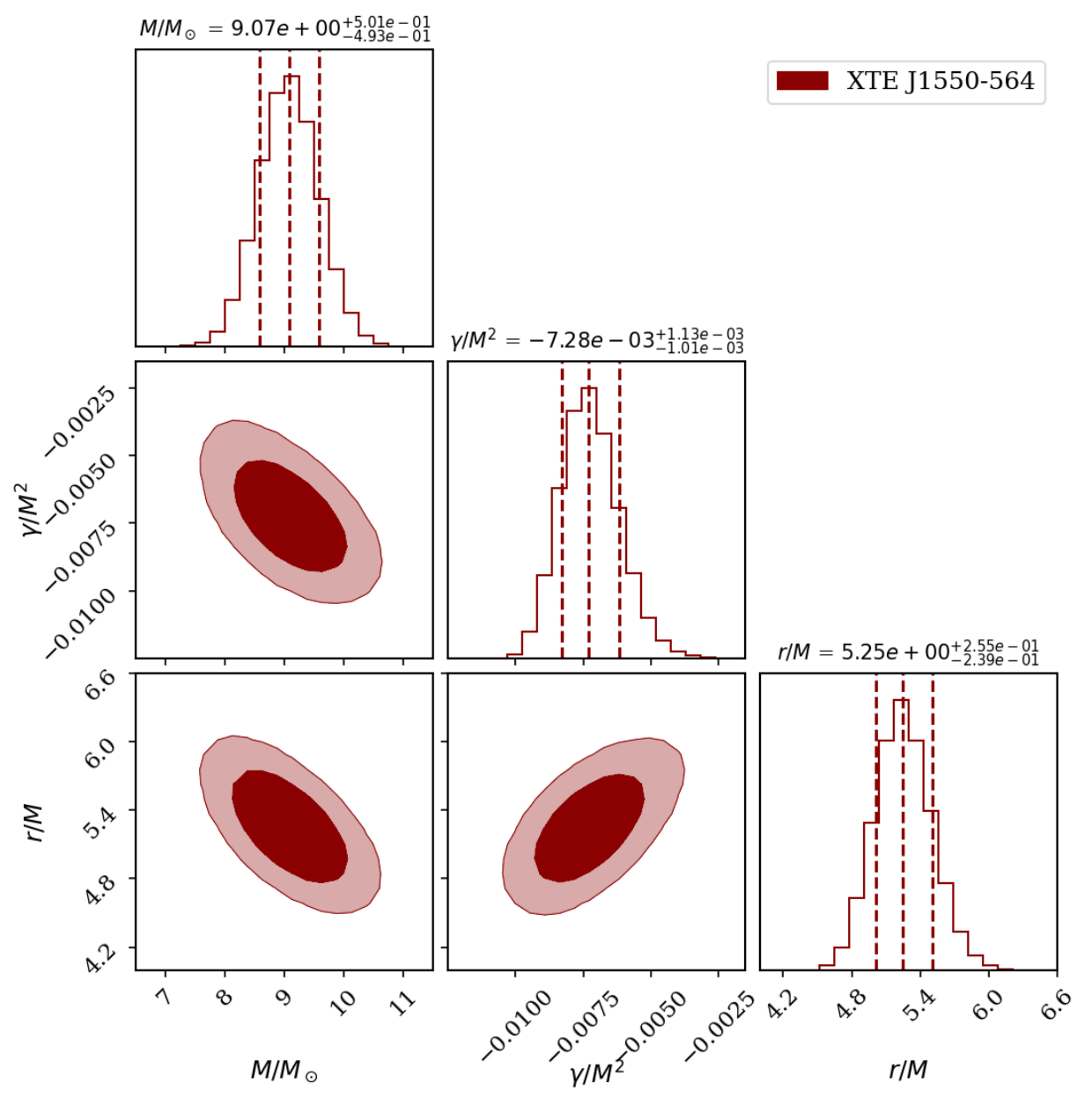}\label{fig:mcmc-rp-XTE2}\caption{RP model}
  \end{subfigure}\hfill
  \begin{subfigure}{0.5\linewidth}
    \centering
    \includegraphics[width=\linewidth]{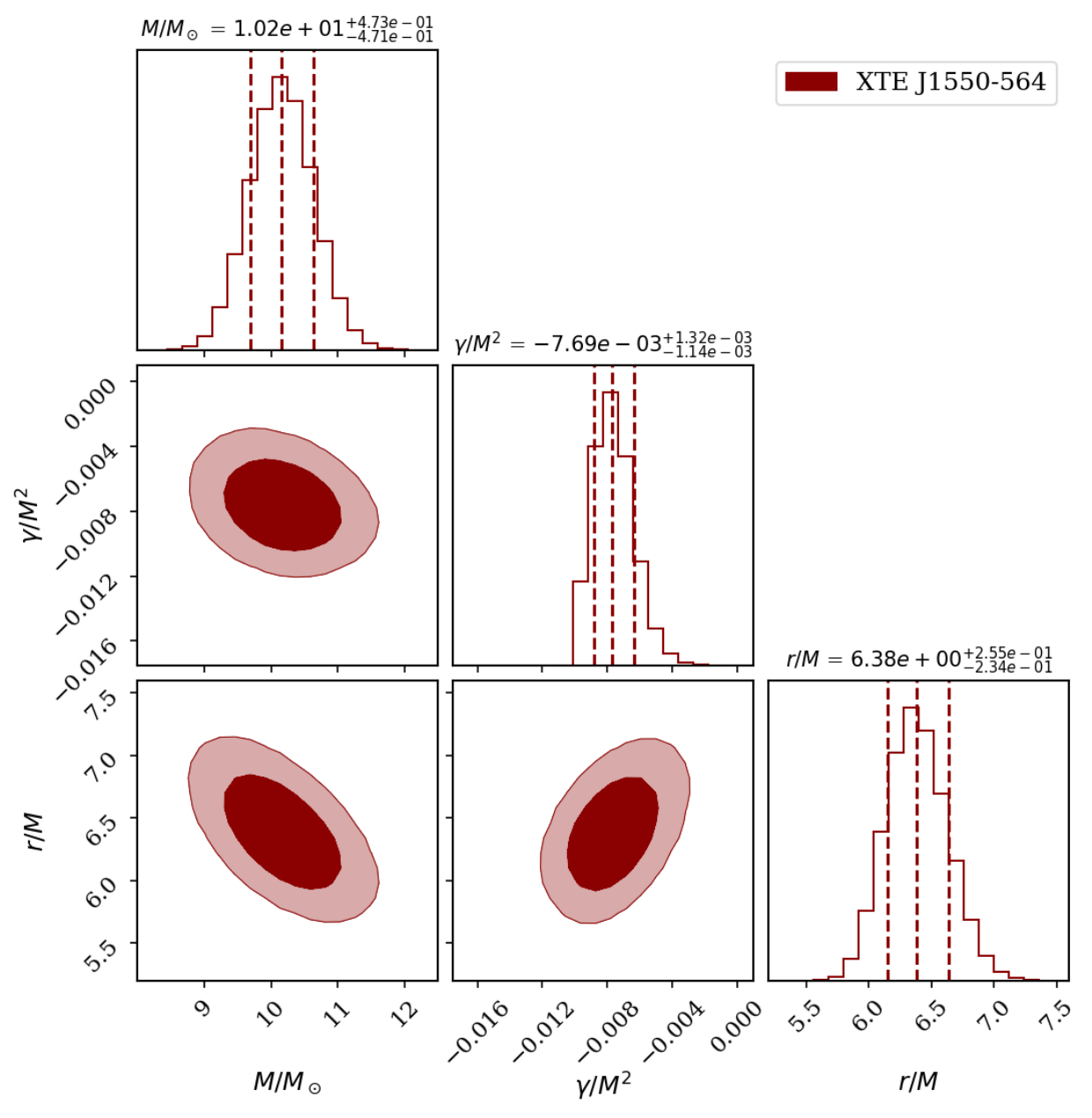}\label{fig:mcmc-wd-XTE2}\caption{WD model}
  \end{subfigure}
  
  \vspace{1em}
  
  \begin{subfigure}{0.5\linewidth}
    \centering
    \includegraphics[width=\linewidth]{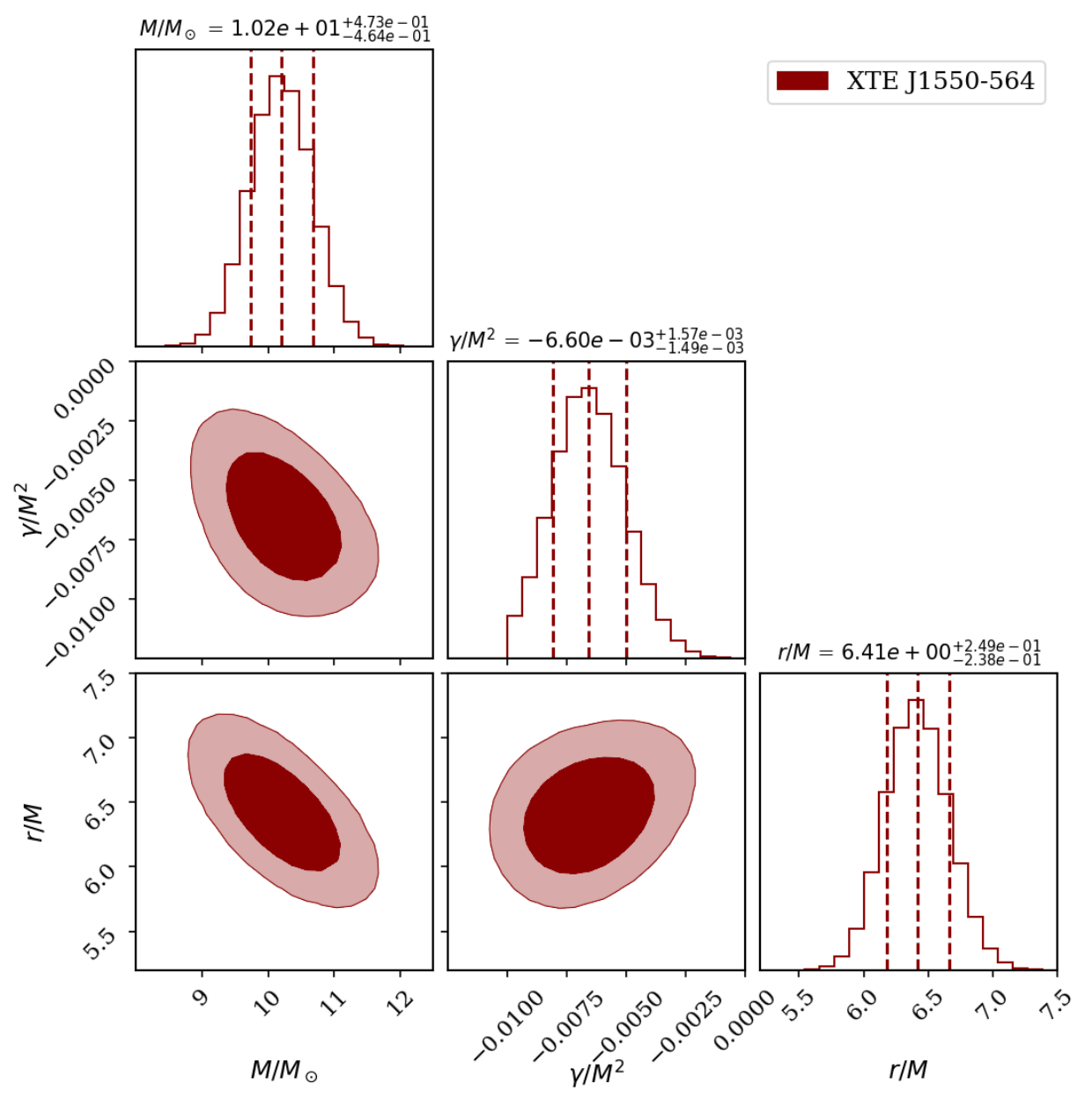}\label{fig:mcmc-er3-XTE2}\caption{ER3 model}
  \end{subfigure}
  \caption{Posterior distribution on BH parameters obtained within (a) RP, (b) WD, and (c) ER3 models from QPO observations of XTE J1550-564}
  \label{fig:mcmc-XTE2}
\end{figure*}

\begin{figure*}[ht!]
  \centering
  \begin{subfigure}{0.5\linewidth}
    \centering
    \includegraphics[width=\linewidth]{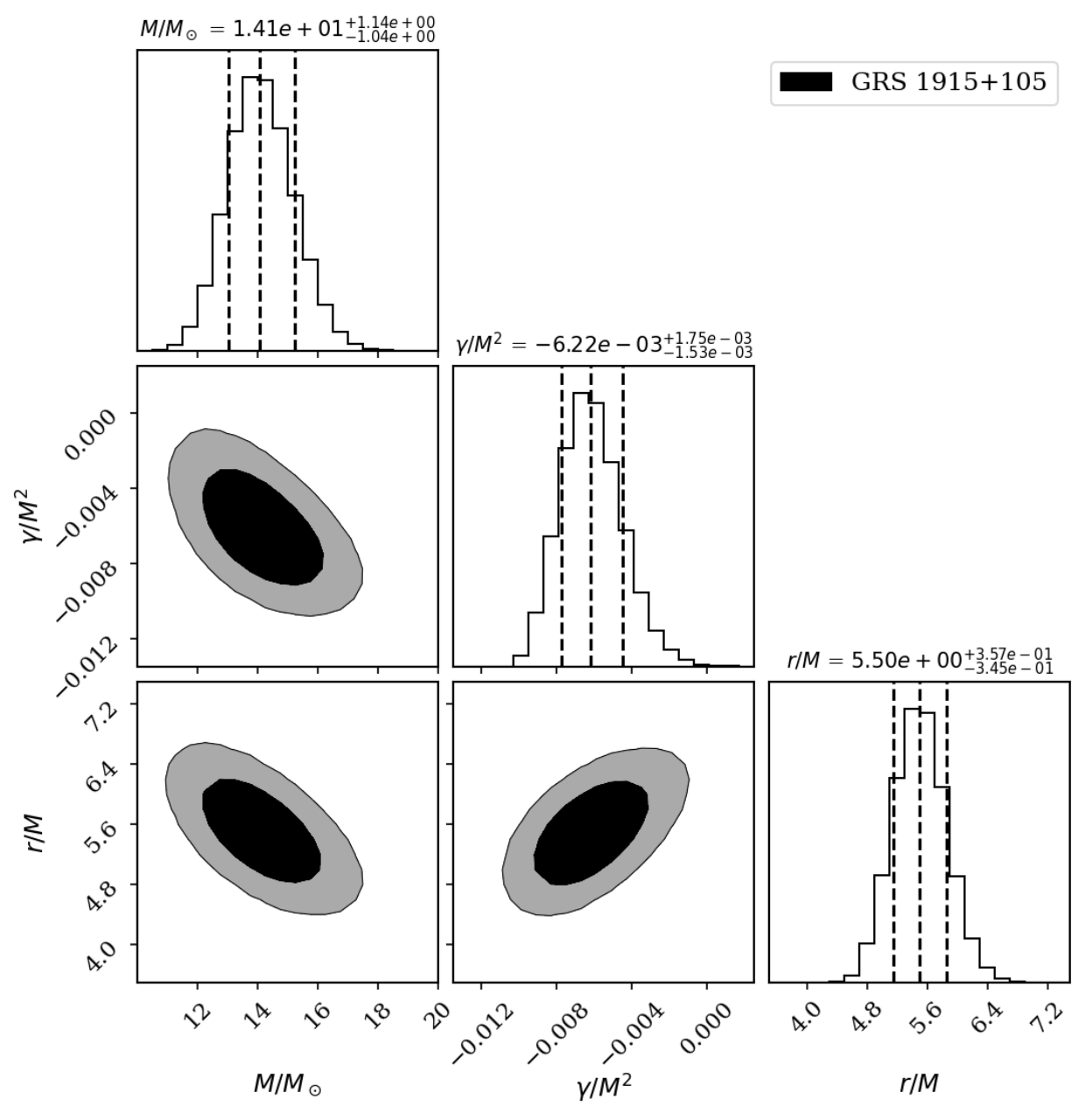}\label{fig:mcmc-rp-GRS}\caption{RP model}
  \end{subfigure}\hfill
  \begin{subfigure}{0.5\linewidth}
    \centering
    \includegraphics[width=\linewidth]{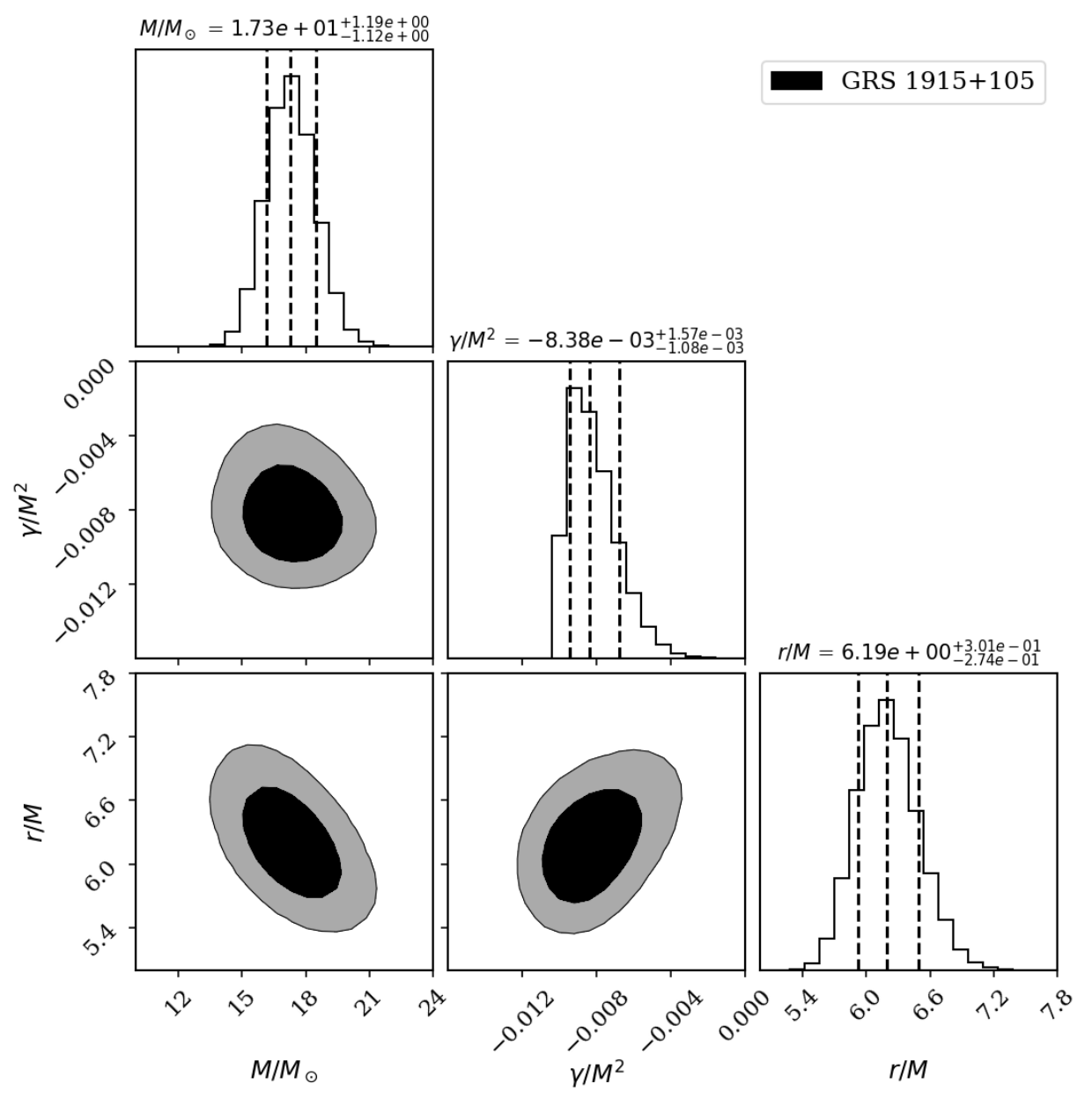}\label{fig:mcmc-wd-GRS}\caption{WD model}
  \end{subfigure}
  
  \vspace{1em}
  
  \begin{subfigure}{0.5\linewidth}
    \centering
    \includegraphics[width=\linewidth]{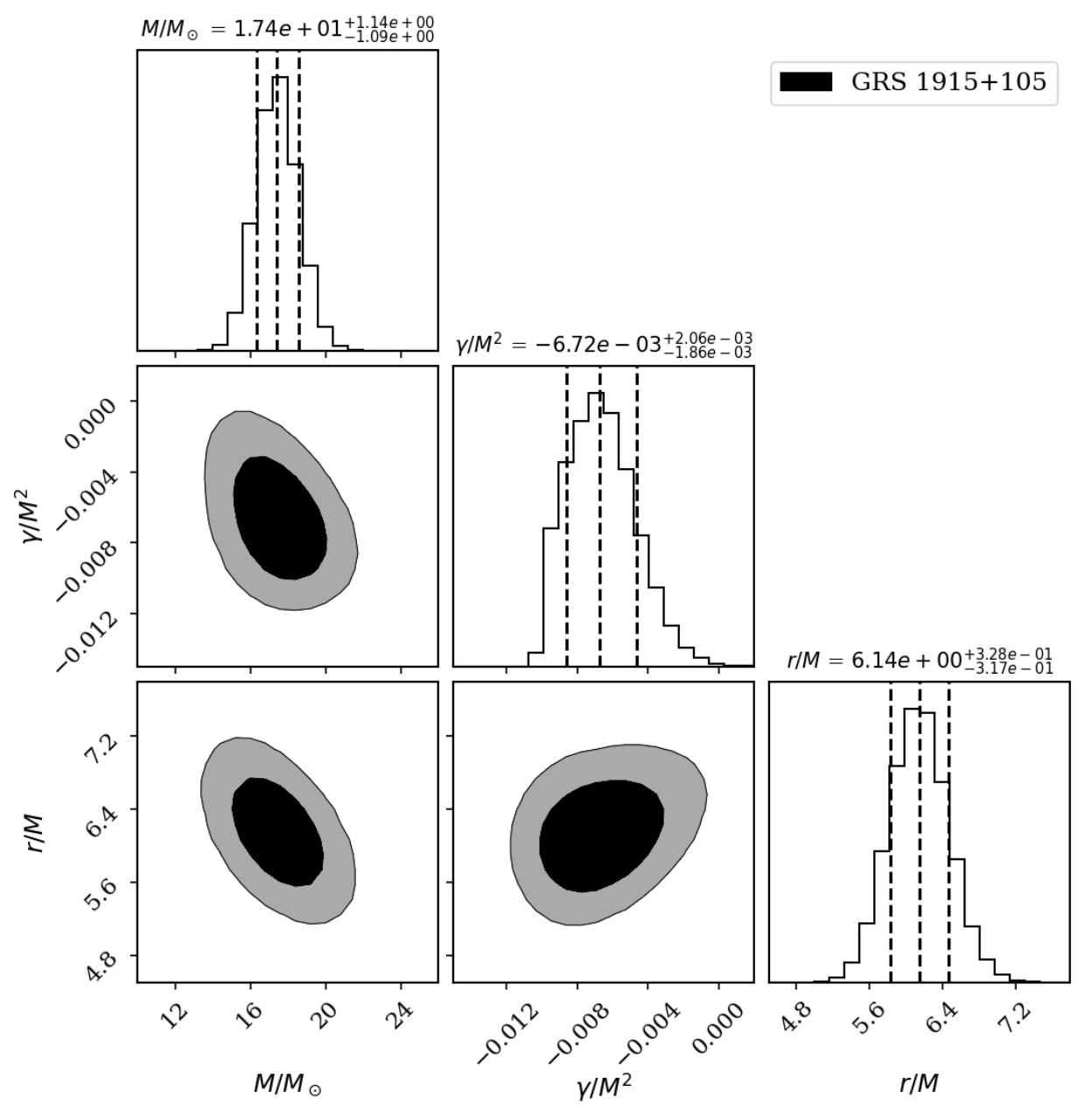}\label{fig:mcmc-er3-GRS}\caption{ER3 model}
  \end{subfigure}
  \caption{Posterior distribution on BH parameters obtained within (a) RP, (b) WD, and (c) ER3 models from QPO observations of GRS 1915+105}
  \label{fig:mcmc-GRS}
\end{figure*}

\begin{figure*}[ht!]
  \centering
  \begin{subfigure}{0.5\linewidth}
    \centering
    \includegraphics[width=\linewidth]{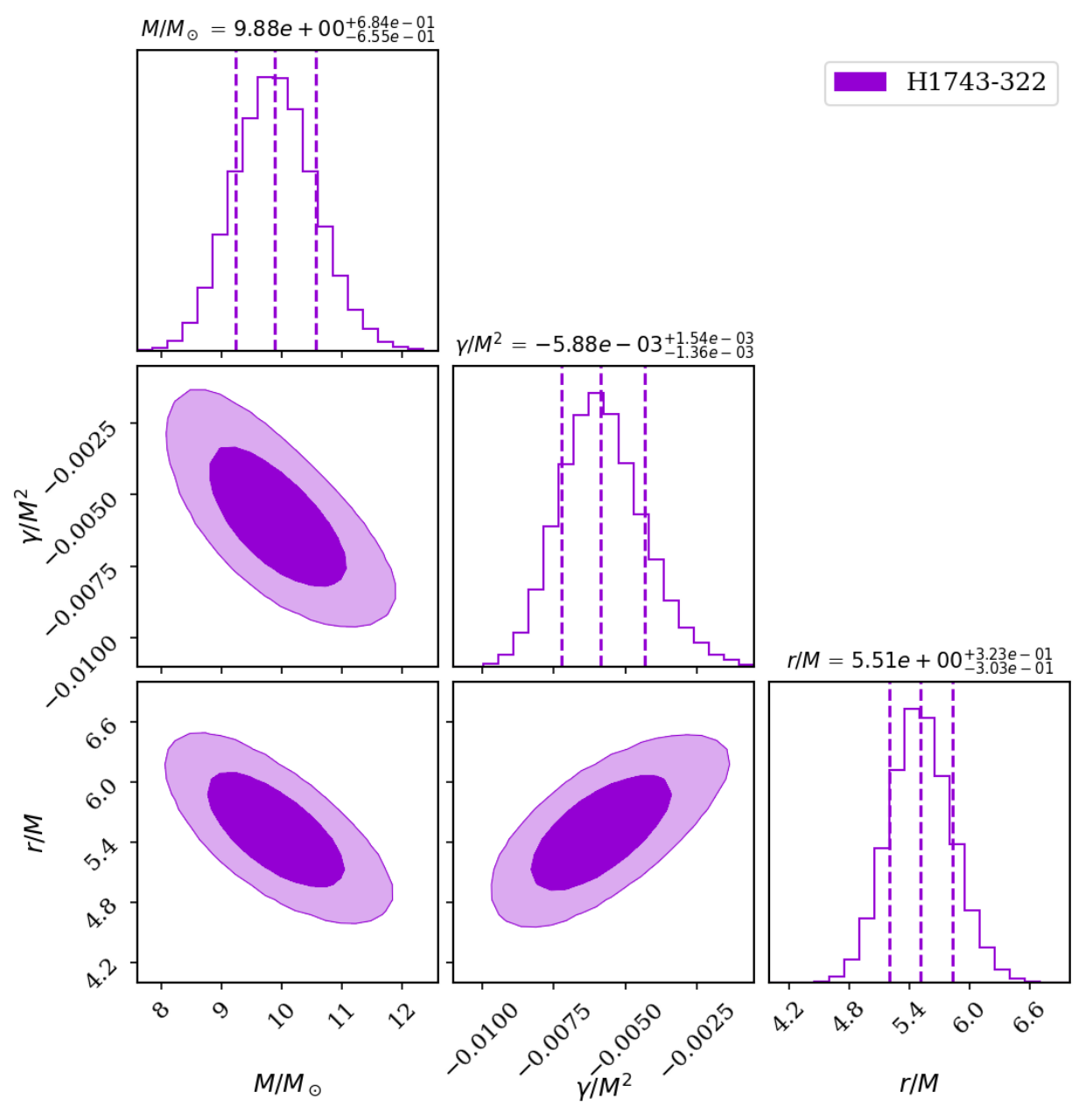}\label{fig:mcmc-rp-H1}\caption{RP model}
  \end{subfigure}\hfill
  \begin{subfigure}{0.5\linewidth}
    \centering
    \includegraphics[width=\linewidth]{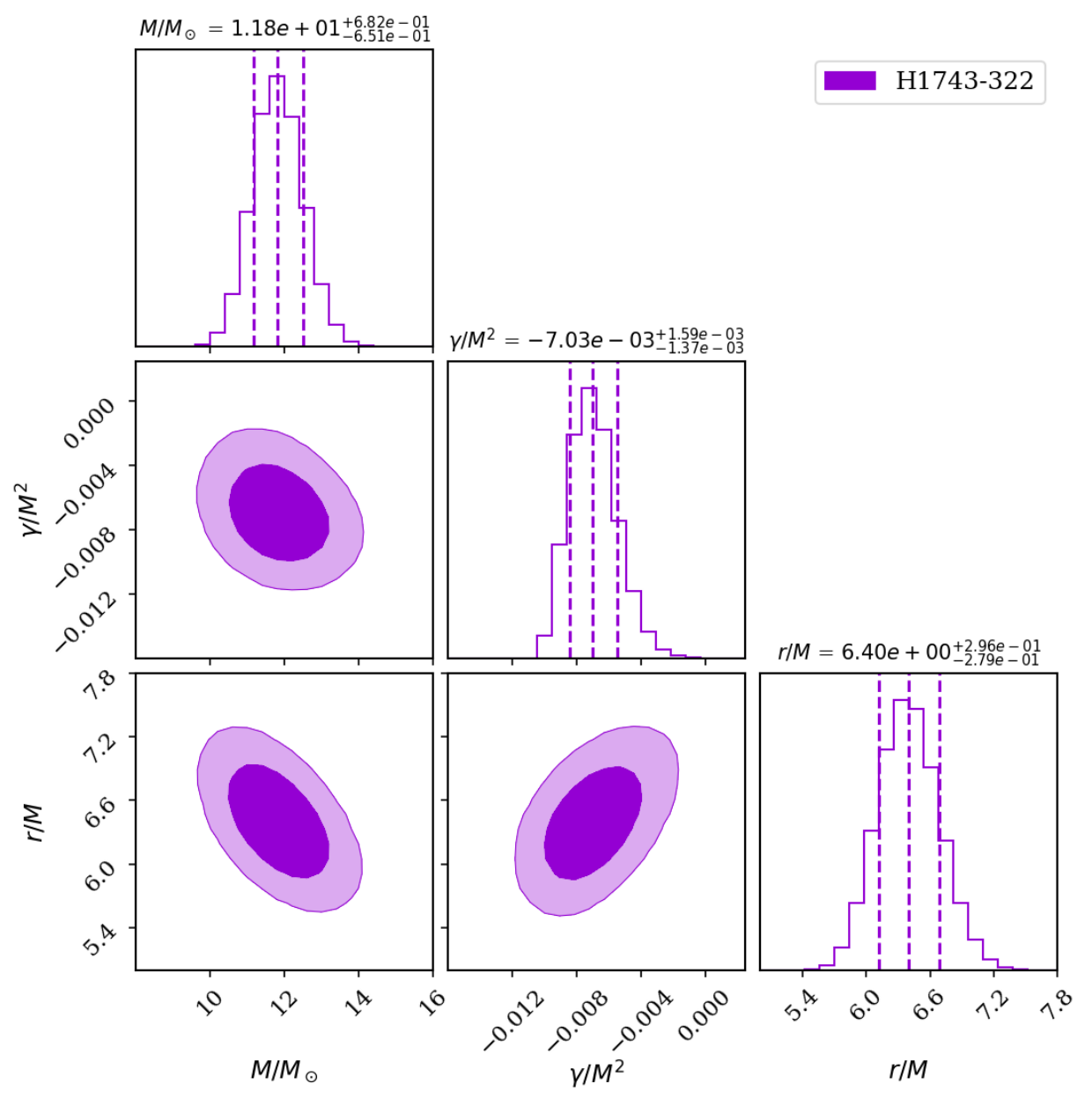}\label{fig:mcmc-wd-H1}\caption{WD model}
  \end{subfigure}
  
  \vspace{1em}
  
  \begin{subfigure}{0.5\linewidth}
    \centering
    \includegraphics[width=\linewidth]{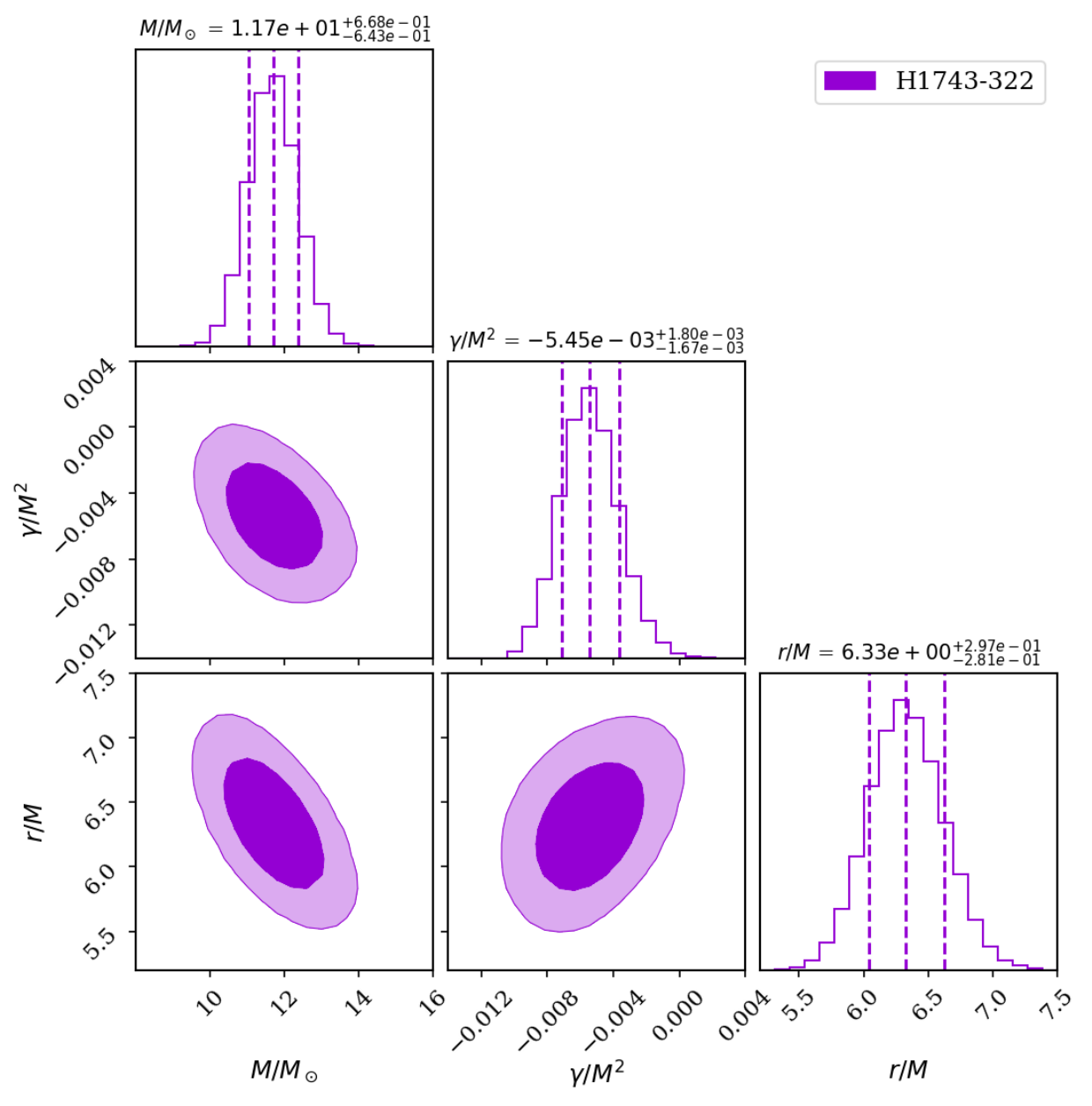}\label{fig:mcmc-er3-H1}\caption{ER3 model}
  \end{subfigure}
  \caption{Posterior distribution on BH parameters obtained within (a) RP, (b) WD, and (c) ER3 models from QPO observations of H1743-322}
  \label{fig:mcmc-H1}
\end{figure*}

\begin{figure*}[ht!]
  \centering
  \begin{subfigure}{0.5\linewidth}
    \centering
    \includegraphics[width=\linewidth]{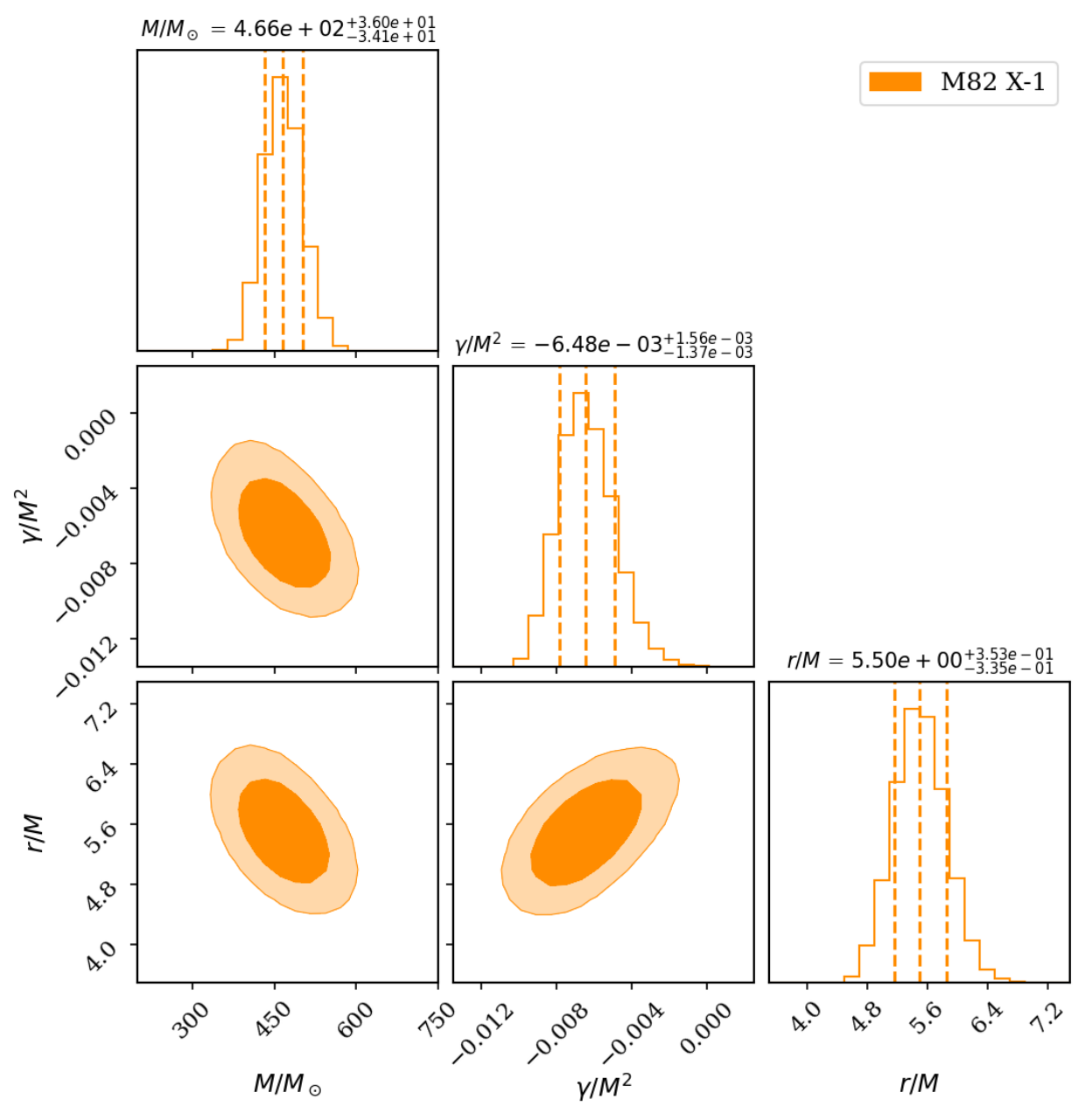}\label{fig:mcmc-rp-M8}\caption{RP model}
  \end{subfigure}\hfill
  \begin{subfigure}{0.5\linewidth}
    \centering
    \includegraphics[width=\linewidth]{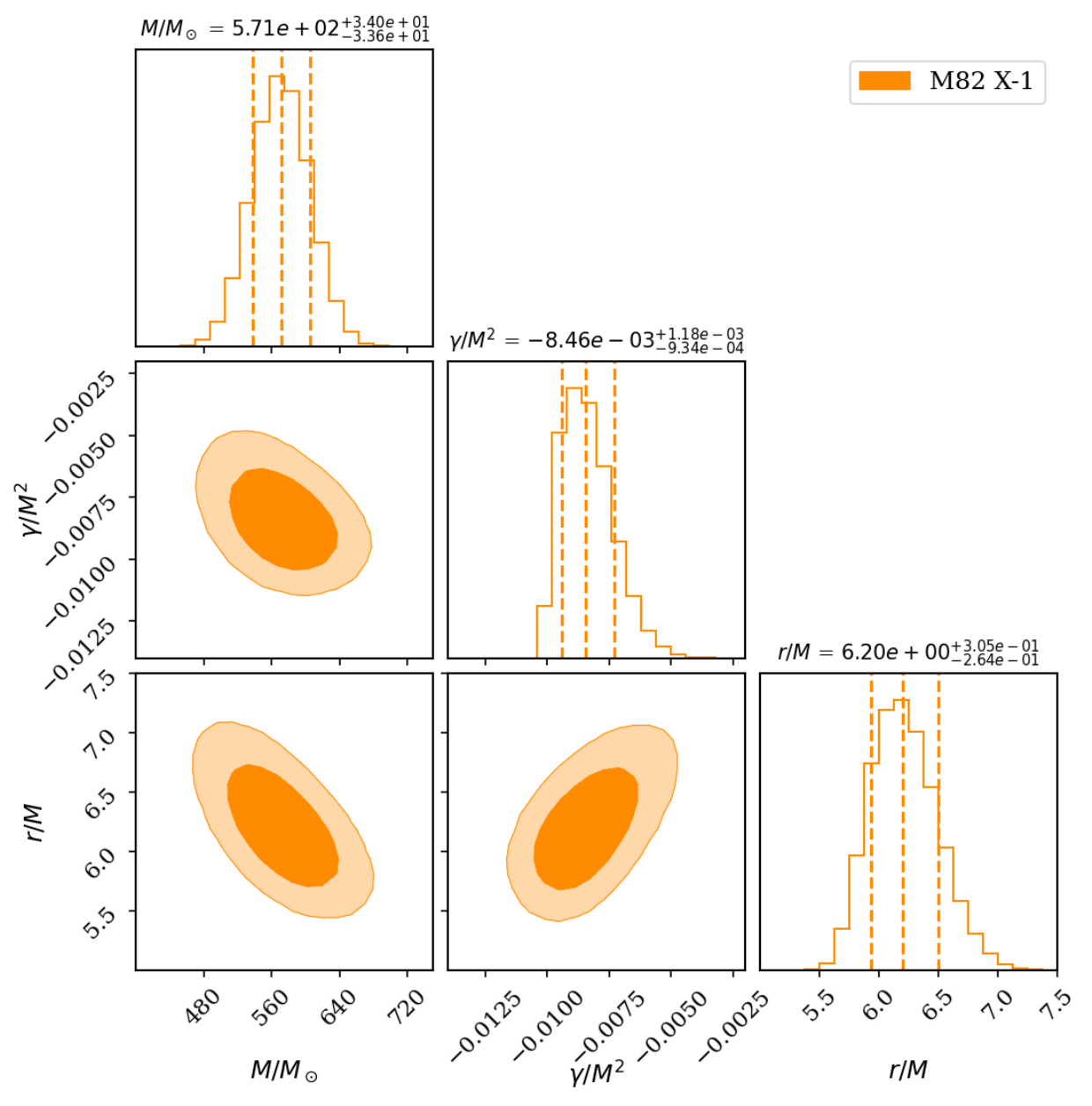}\label{fig:mcmc-wd-M8}\caption{WD model}
  \end{subfigure}
  
  \vspace{1em}
  
  \begin{subfigure}{0.5\linewidth}
    \centering
    \includegraphics[width=\linewidth]{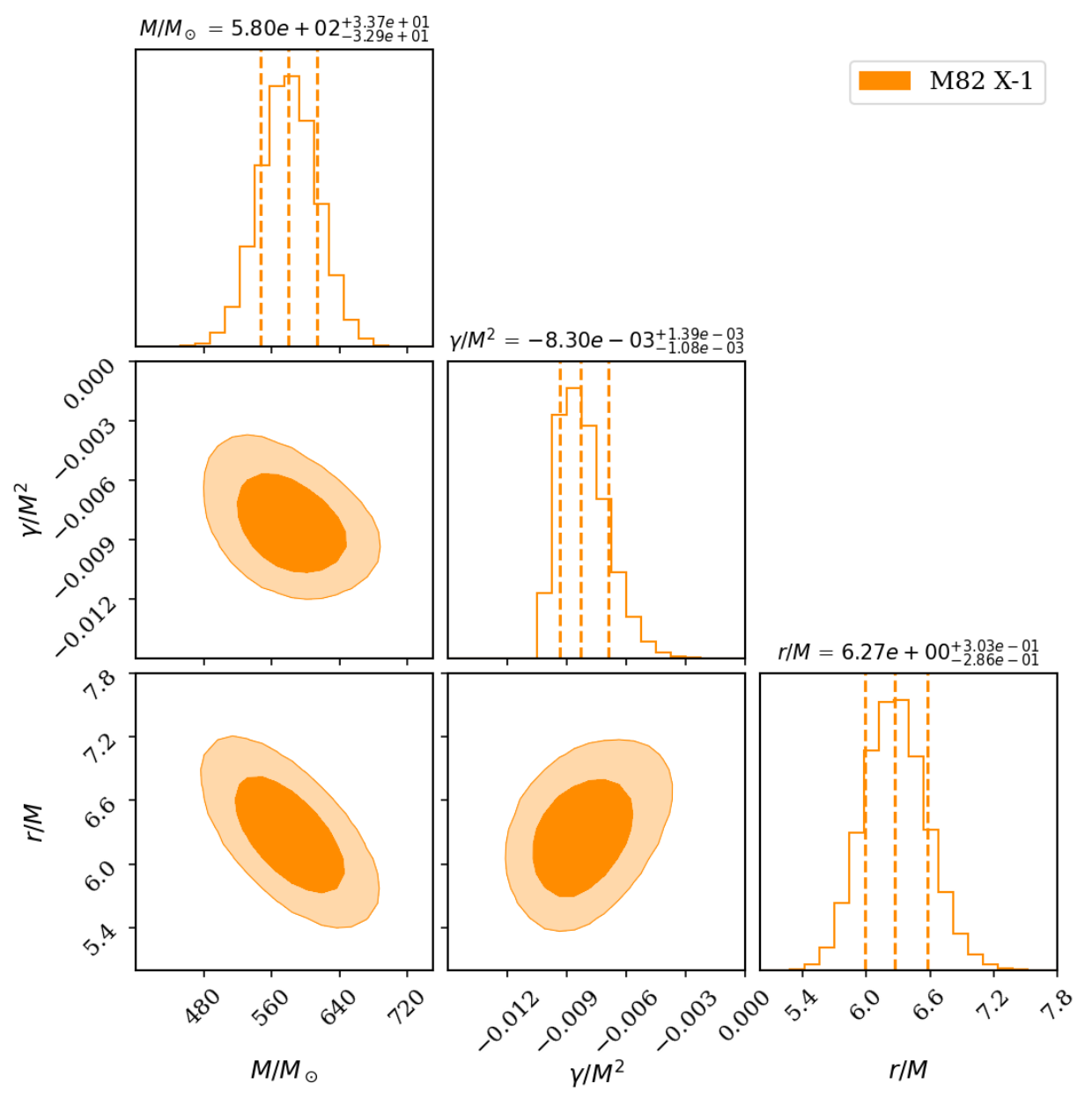}\label{fig:mcmc-er3-M8}\caption{ER3 model}
  \end{subfigure}
  \caption{Posterior distribution on BH parameters obtained within (a) RP, (b) WD, and (c) ER3 models from QPO observations of M82 X-1}
  \label{fig:mcmc-M8}
\end{figure*}

\begin{figure*}[ht!]
  \centering
  \begin{subfigure}{0.5\linewidth}
    \centering
    \includegraphics[width=\linewidth]{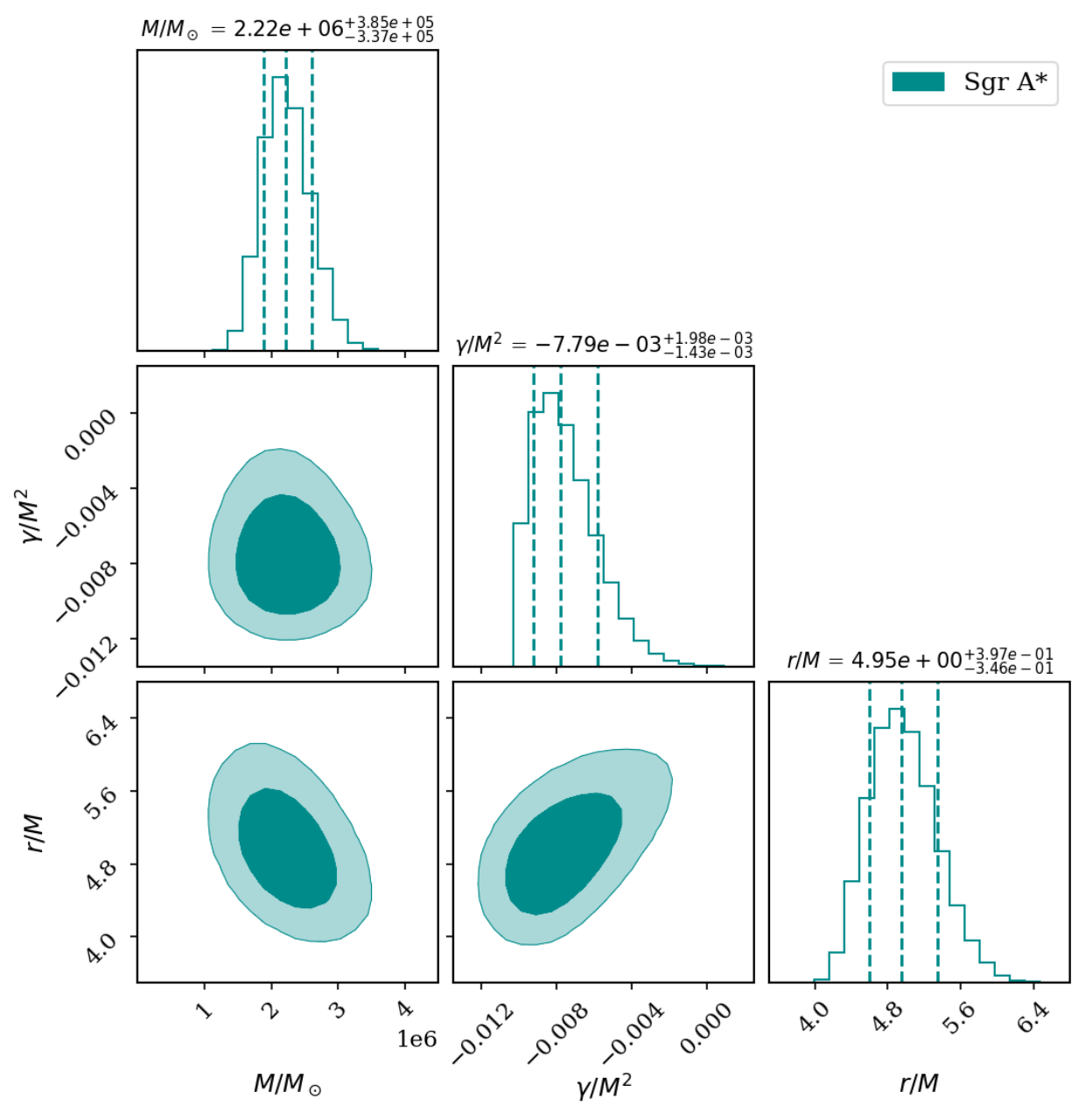}\label{fig:mcmc-rp-Sg}\caption{RP model}
  \end{subfigure}\hfill
  \begin{subfigure}{0.5\linewidth}
    \centering
    \includegraphics[width=\linewidth]{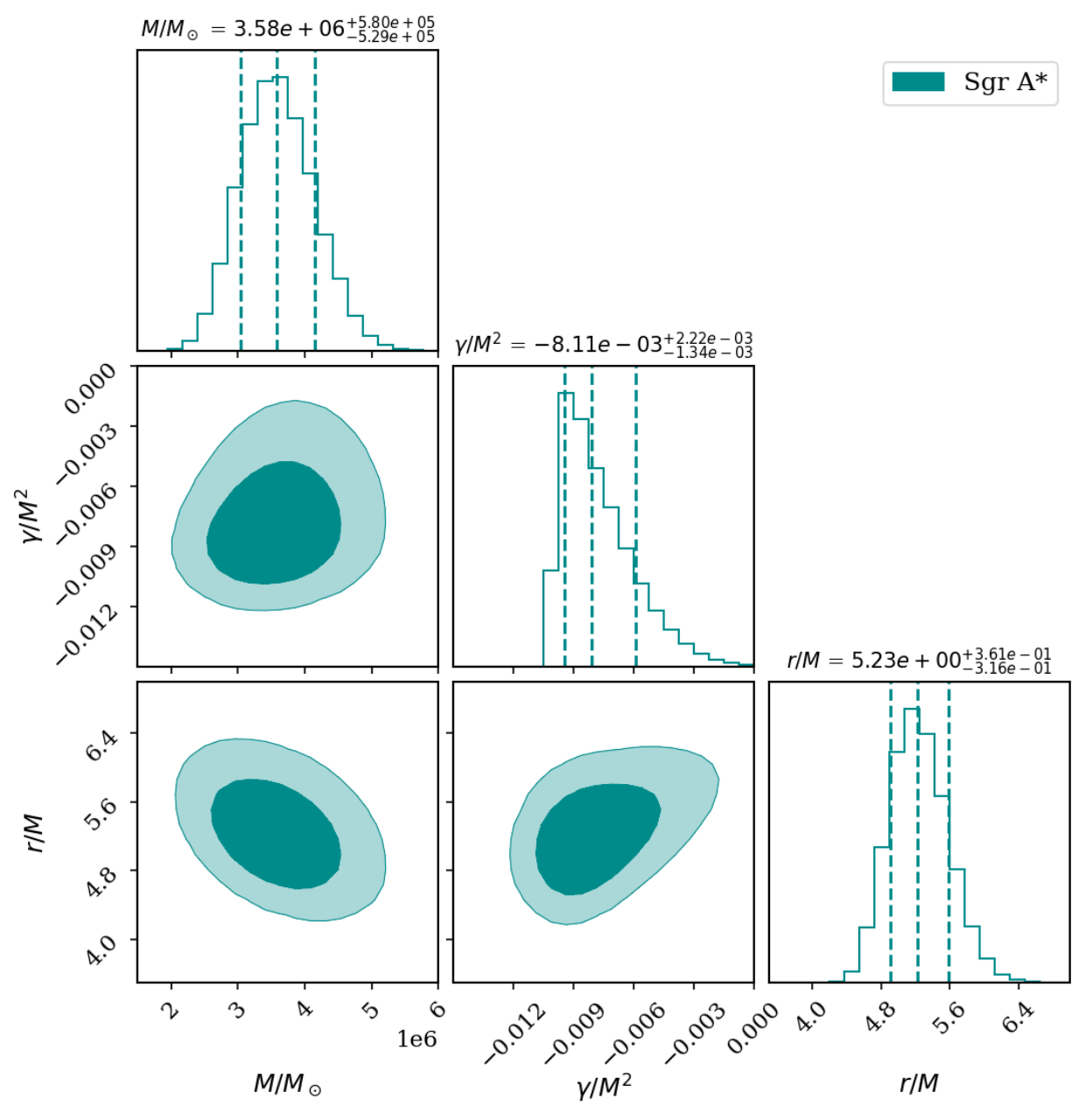}\label{fig:mcmc-wd-Sg}\caption{WD model}
  \end{subfigure}
  
  \vspace{1em}
  
  \begin{subfigure}{0.5\linewidth}
    \centering
    \includegraphics[width=\linewidth]{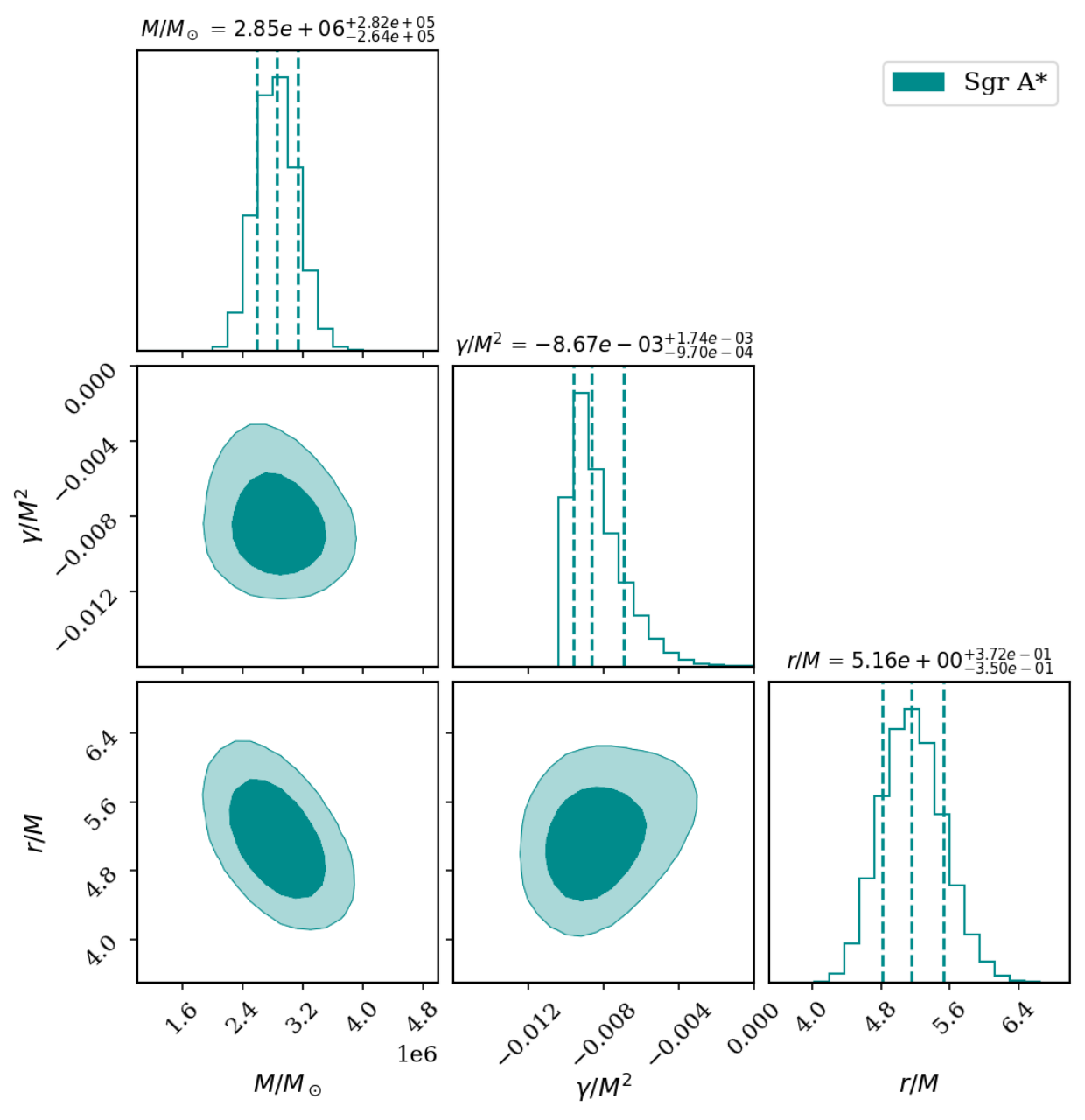}\label{fig:mcmc-er3-Sg}\caption{ER3 model}
  \end{subfigure}
  \caption{Posterior distribution on BH parameters obtained within (a) RP, (b) WD, and (c) ER3 models from QPO observations of Sgr A*}
  \label{fig:mcmc-Sg}
\end{figure*}

\begin{table*}[htb]
\centering
\captionsetup{width=\textwidth,font=small}
\setlength{\tabcolsep}{6pt}%
\setlength{\extrarowheight}{2.5pt}%
\begin{tabular}{|c|c|c|c|c|}
\hline
\textbf{Model} & \textbf{QPO X-ray Source} & $\bf M(M_{\odot})$ & $\bf r/M$ & $\bf \gamma/M^2$ \\ \hline
\multirow{7}{*}{\bf RP}
 & GRO J1655-40   & $5.46\pm 0.26$ & $5.43^{+0.22}_{-0.21}$ & $-6.35^{+0.98}_{-0.89}\times10^{-3}$ \\[0.2cm]
 & XTE J1550-564  & $9.07^{+0.50}_{-0.49}$ & $5.25^{+0.25}_{-0.24}$ & $-7.28^{+1.13}_{-1.01}\times 10^{-3}$ \\[0.2cm]
 & XTE J1859+226  & $8.55^{+0.37}_{-0.36}$ & $6.34^{+0.22}_{-0.21}$ & $-5.23^{+1.06}_{-0.96}\times 10^{-3}$ \\[0.2cm]
 & GRS 1915+105   & $14.10^{+1.14}_{-1.04}$ & $5.50^{+0.35}_{-0.34}$ & $-6.22^{+1.75}_{-1.53}\times 10^{-3}$ \\[0.2cm]
 & H1743-322      & $9.88^{+0.68}_{-0.65}$ & $5.51^{+0.32}_{-0.30}$ & $-5.88^{+1.54}_{-1.36}\times 10^{-3}$ \\[0.2cm]
 & M82 X-1        & $4.66^{+0.36}_{-0.34}\times 10^2$ & $5.50^{+0.35}_{-0.33}$ & $-6.48^{+1.56}_{-1.37}\times 10^{-3}$ \\[0.2cm]
 & Sgr A*         & $2.22^{+0.38}_{-0.33} \times 10^6$ & $4.95^{+0.39}_{-0.34}$ & $-7.79^{+1.98}_{-1.43}\times 10^{-3}$ \\[0.2cm] \hline
\multirow{7}{*}{\bf WD}
 & GRO J1655-40   & $6.03^{+0.24}_{-0.23}$ & $6.77^{+0.22}_{-0.21}$ & $-5.49^{+1.09}_{-1.00}\times 10^{-3}$ \\[0.2cm]
 & XTE J1550-564  & $10.20\pm 0.47$ & $6.38^{+0.25}_{-0.23}$ & $-7.69^{+1.32}_{-1.14}\times 10^{-3}$ \\[0.2cm]
 & XTE J1859+226  & $9.24\pm 0.33$ & $7.40^{+0.21}_{-0.19}$ & $-8.74^{+0.87}_{-0.72}\times 10^{-3}$ \\[0.2cm]
 & GRS 1915+105   & $17.30^{+1.19}_{-1.12}$ & $6.19^{+0.30}_{-0.27}$ & $-8.38^{+1.57}_{-1.08}\times 10^{-3}$ \\[0.2cm]
 & H1743-322      & $11.80^{+0.68}_{-0.65}$ & $6.40^{+0.29}_{-0.27}$ & $-7.03^{+1.59}_{-1.37}\times 10^{-3}$ \\[0.2cm]
 & M82 X-1        & $5.71^{+0.34}_{-0.33}\times10^2$ & $6.20^{+0.30}_{-0.26}$ & $-8.46^{+1.18}_{-0.93}\times 10^{-3}$ \\[0.2cm]
 & Sgr A*         & $3.58^{+0.58}_{-0.52}\times 10^6$ & $5.23^{+0.36}_{-0.31}$ & $-8.11^{+2.22}_{-1.34}\times 10^{-3}$ \\[0.2cm] \hline
\multirow{7}{*}{\bf ER3}
 & GRO J1655-40   & $6.00^{+0.24}_{-0.23}$ & $6.72^{+0.22}_{-0.21}$ & $-4.95^{+1.16}_{-1.08}\times 10^{-3}$ \\[0.2cm]
 & XTE J1550-564  & $10.2^{+0.47}_{-0.46}$ & $6.41^{+0.25}_{-0.23}$ & $-6.60^{+1.57}_{-1.49}\times 10^{-3}$ \\[0.2cm]
 & XTE J1859+226  & $9.46^{+0.32}_{-0.31}$ & $8.43^{+0.22}_{-0.21}$ & $-9.65^{+0.54}_{-0.26}\times 10^{-3}$ \\[0.2cm]
 & GRS 1915+105   & $17.40^{+1.14}_{-1.09}$ & $6.14^{+0.32}_{-0.31}$ & $-6.72^{+2.06}_{-1.86}\times 10^{-3}$ \\[0.2cm]
 & H1743-322      & $11.70^{+0.66}_{-0.64}$ & $6.33^{+0.29}_{-0.28}$ & $-5.45^{+1.80}_{-1.67}\times 10^{-3}$ \\[0.2cm]
 & M82 X-1        & $5.80^{+0.33}_{-0.32}\times 10^2$ & $6.27^{+0.30}_{-0.28}$ & $-8.30^{+1.39}_{-1.08}\times 10^{-3}$ \\[0.2cm]
 & Sgr A*         & $2.85^{+0.28}_{-0.26}\times 10^6$ & $5.16^{+0.37}_{-0.35}$ & $-8.67^{+1.74}_{-0.97}\times 10^{-3}$ \\[0.2cm] \hline 
\end{tabular}
\caption{Best-fit values of quantum corrected BH parameters from seven QPO X-ray binary sources obtained at $1\sigma$ confidence intervals.}
\label{tab:posterior}
\end{table*}

The posterior distributions of $(M,\,r/M,\,\gamma/M^{2})$ obtained using seven different BH X-ray binary sources for RP, WD and ER3 models are shown as corner plots in Fig.(\ref{fig:mcmc-GRO}), Fig.(\ref{fig:mcmc-XTE1}), Fig.(\ref{fig:mcmc-XTE2}), Fig.(\ref{fig:mcmc-GRS}), Fig.(\ref{fig:mcmc-H1}), Fig.(\ref{fig:mcmc-M8}), Fig.(\ref{fig:mcmc-Sg}), and their corresponding best-fit values are listed in Table.(\ref{tab:posterior}). For most of the sources, the posteriors are single-peaked, and the contours of the determined parameters are close to elliptical shapes. Furthermore, we observe noticeable correlations among these three parameters in the corner plots: $M$ is anti-correlated with both $r/M$ and $\gamma/M^{2}$, while $\gamma/M^{2}$ is positively correlated with $r/M$. This behavior follows from the structure of the QPO frequencies, where both $\nu_U$ and $\nu_L$ scale as $1/M$, decrease with $r/M$, and increase with $\gamma$ at fixed $r/M$. Here, we observe strong correlations in the RP model, where both $\nu_U$ and $\nu_L$ are dominated by $\nu_\phi$, and weaker correlations in the WD and ER3 models, where $\nu_L$ and $\nu_U$ have different combinations of $\nu_\phi$ and $\nu_r$. The posterior masses obtained in the RP model are close to the dynamical masses of Table.(\ref{tab:prior}), whereas the WD and ER3 models require larger masses to reproduce the observed frequencies, which suggests that the RP model provides a more consistent description of the data. For Sgr~A$^\star$, all three models give masses below the dynamical value.

For all three models, the posterior of $\gamma/M^{2}$ has negative values, whose best-fit values lie in the range $-9.7\times10^{-3}\leq\gamma/M^{2}\leq-4.9\times10^{-3}$. From Eq.(\ref{risco1}), we have seen that the ISCO moves inward as $\gamma<0$, which allows stable circular orbits below $6M$. However, for Sgr A$^{*}$ in all three models, and for XTE~J1859+226 in the WD and ER3 models, $\gamma/M^{2}$ posterior reaches the lower edge of the prior (i.e., $\gamma/M^{2}=-0.01$), so for these cases only the upper limit on $\gamma/M^{2}$ is determined by the data.

Since QPOs originate from stable circular orbits, it is important to investigate whether the inferred orbital radius lies outside the ISCO, i.e., $r>r_{\rm ISCO}(\gamma)$. In order to analyze this thoroughly, we first determine $r_{\rm ISCO}$ for each best-fit value of $\gamma/M^{2}$ (listed in Table.(\ref{tab:posterior})). Thus by setting $\Omega_r$ to be zero in Eq.(\ref{omega-r}) at $r_{\text{ISCO}}$, we obtain the value of $r_{\rm ISCO}/M$ for each best-fit value of $\gamma/M^{2}$, as summaried in Table.(\ref{tab:isco}).  For all sources and all three models, the best-fit radii lie outside the ISCO, with $\Delta r\equiv r-r_{\rm ISCO}\simeq0.4$-$1.3\,M$ in the RP model and $\Delta r\simeq0.8$-$4.3\,M$ in the WD and ER3 models, so that the inferred QPO orbits are stable.


\begin{table*}[htb]
\centering
\setlength{\tabcolsep}{6pt}%
\setlength{\extrarowheight}{2.5pt}%
\small
\begin{tabular}{|c|c|c|c|c|c|c|}
\hline
\multirow{2}{*}{\bf Source}
  & \multicolumn{2}{c|}{\bf RP} & \multicolumn{2}{c|}{\bf WD} & \multicolumn{2}{c|}{\bf ER3} \\[0.2cm]
\cline{2-7}
  & $r/M$ & $r_{\rm ISCO}/M$ & $r/M$ & $r_{\rm ISCO}/M$ & $r/M$ & $r_{\rm ISCO}/M$ \\
\hline
GRO J1655-40  & 5.43 & 4.83 & 6.77 & 5.01 & 6.72 & 5.12\\[0.2cm]
XTE J1550-564 & 5.25 & 4.63 & 6.38 & 4.54 & 6.41 & 4.78\\[0.2cm]
XTE J1859+226 & 6.34 & 5.06 & 7.40 & 4.31 & 8.43 & 4.11\\[0.2cm]
GRS 1915+105  & 5.50 & 4.86 & 6.19 & 4.39 & 6.14 & 4.75\\[0.2cm]
H1743-322     & 5.51 & 4.93 & 6.40 & 4.68 & 6.33 & 5.02\\[0.2cm]
M82 X-1       & 5.50 & 4.80 & 6.20 & 4.37 & 6.27 & 4.41\\[0.2cm]
Sgr A$^{*}$   & 4.95 & 4.52 & 5.23 & 4.45 & 5.16 & 4.33\\[0.2cm]
\hline
\end{tabular}
\caption{Best-fit orbital radius $r/M$ and corresponding ISCO radius $r_{\rm ISCO}/M$, for RP, WD and ER3 models.}
\label{tab:isco}
\end{table*}

Finally, we note that due to the correlation between $\gamma/M^{2}$ and $r/M$, the preferred sign of $\gamma$ depends partly on the prior adopted for the orbital radius. In addition, the present metric is static, whereas the observed BHs may be rotating, and a negative $\gamma$ can partly mimic the inward shift of the ISCO produced by spin. Our results should therefore be regarded as observational constraints on the quantum correction parameter rather than as evidence for a non-zero $\gamma$.

Furthermore, it is interesting to compare our results with those of \cite{Sui:2026nlg}, where the constraint on the non-local parameter $\alpha/M\le0.452$ is obtained by imposing the resonance condition $3{:}2$. Although the origin of non-locality is different, the two geometries behave in a qualitatively similar way when $\alpha>0$ and $\gamma<0$.  In both cases, the ISCO move inward, and the upper QPO frequency at resonance increases. Moreover, \cite{Sui:2026nlg} finds that the ER3 and WD models give identical resonant radii and upper frequencies, which is similar to our posterior analysis.

\section{Thermodynamic Properties of Accreation Disk} \label{SEC-ACC-Disc}

\begin{figure*}[htbp]
    \centering
    \begin{tikzpicture}
        \node[anchor=south west, inner sep=0] (img) at (0,0)
            {\includegraphics[width=0.497\textwidth]{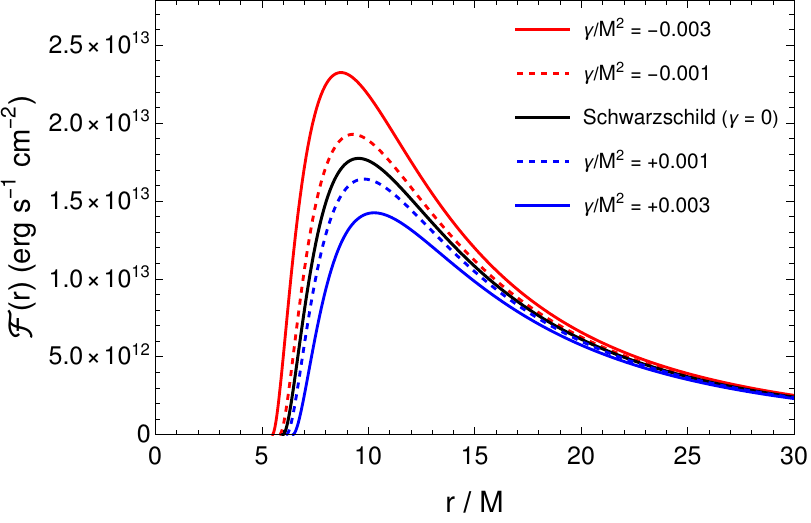}};
        \node[anchor=north west, font=\sffamily\large, xshift=50pt, yshift=-5pt]
            at (img.north west) {(a)};
    \end{tikzpicture}
     \begin{tikzpicture}
        \node[anchor=south west, inner sep=0] (img) at (0,0)
            {\includegraphics[width=0.48\textwidth]{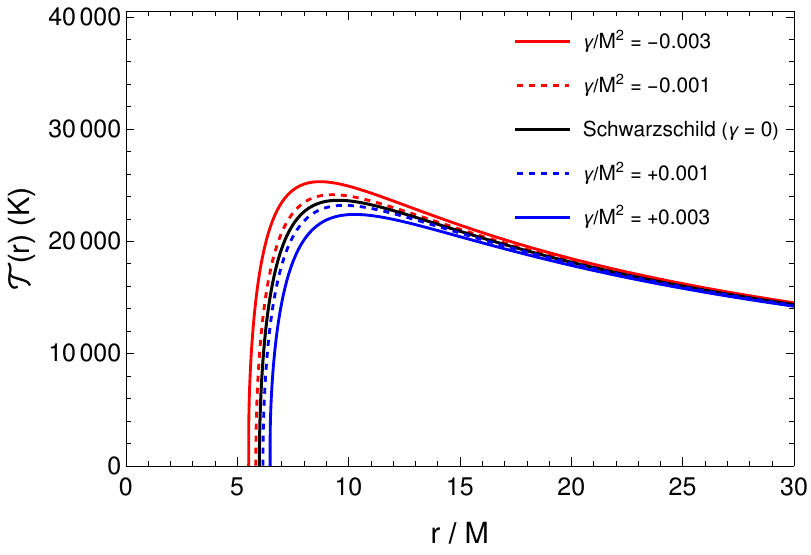}};
        \node[anchor=north west, font=\sffamily\large, xshift=42pt, yshift=-10pt]
            at (img.north west) {(b)};
    \end{tikzpicture}
    \caption{Variations of the energy flux $\mathcal{F}(r)$ and radiation temperature $\mathcal{T}(r)$ of a disk around a quantum corrected BH with the radial distance $\frac{r}{M}$ for varying values of $\frac{\gamma}{M^2}$.}\label{plot-flux}
\end{figure*}

In this section, we employ the Novikov–Thorne model, which posits that the accretion disk around the central BH is geometrically thin and optically thick \cite{Page1974,Thorne1974,Joshi2014}. The thin accretion disk model describes a disk in a quasi-steady state within the equatorial plane of a stationary, axially symmetric space-time. The height of the disk $h$, defined as its maximum vertical half-thickness, is significantly less than its horizontal radius $r$. In hydrodynamic equilibrium, the disk prevents the accumulation of heat from stresses and dynamical friction by efficiently radiating it across its surface. This effective cooling maintains the disk's thin vertical structure. In steady-state accretion disk models, the mass accretion rate remains constant over time. The thermal properties of the orbiting plasma are characterized by physical quantities averaged over a characteristic time scale, denoted as $\Delta t$, which corresponds to the total orbital period over the azimuthal angle $\Delta \phi =2 \pi$ and the vertical height $h$ \cite{Thorne1974,Joshi2014}. For a geometrically thin accretion disk located in the equatorial plane ($\theta = \pi/2$) around a BH, the mass conservation is governed by the continuity equation as \cite{Shakura1973,Abbas2023},
\begin{equation}
\nabla_\mu (\rho u^\mu) = \frac{1}{\sqrt{-g}} \partial_\mu (\sqrt{-g} \rho u^\mu) = 0, 
\end{equation}
where, $\sqrt{-g}$ is the determinant of the induced background space-time metric. In the steady-state limit, all physical quantities depend only on the radial coordinate $r$. The above equation reads $\sqrt{-g} \rho u^r = \text{constant}$, which represents the conservation of mass flux through concentric rings of the disk. Integrating over a ring in the equatorial plane, the total mass accretion rate is obtained as
\begin{equation}
\dot{M} = - \int_{0}^{2\pi} \mathrm{d}\phi \int \sqrt{-g} \rho u^r \mathrm{d}z. 
\end{equation}
The accreting matter is considered to be confined in a small vertical extent around the equatorial plane. Thus, defining the surface density as $\Sigma(r) = \int \rho \mathrm{d}z$ in the above, we find the total mass accretion rate as
\begin{equation}
\dot{M} = - \int_{0}^{2\pi} \Sigma(r) \,u^r \sqrt{-g} \, \mathrm{d}\phi. 
\end{equation}
The mass accretion rate $\dot{M}$, defined as the inward flux of rest mass, is given by
\be
\dot{M} = -2\pi r \sqrt{\frac{f(r)}{g(r)}}  \Sigma(r) u^r .
\ee
The physical radial component of the four-velocity measured by a local static observer using tetrad frame is $u^{\hat{r}} = \sqrt{g_{rr}} \, u^r$. Thus, expressed directly in terms of the local rest frame the mass accretion rate takes form as
\be
\dot{M} = -2\pi r \sqrt{f(r)} \, \Sigma \, u^{\hat{r}} .
\ee
In local rest frame, the time-averaged energy flux $\mathcal{F}(r)$ radiated per unit proper area from the disk surface due to viscous dissipation is derived from the Novikov–Thorne formalism \cite{Thorne1974,Joshi2014}. Substituting the specific metric determinant and the orbital constants, the flux equation is
\begin{multline}
 \mathcal{F}(r) = -\frac{\dot{M} \sqrt{g(r)}}{4\pi r \sqrt{f(r)}} \frac{\Omega'}{(E - \Omega L)^2} \\ \times \int_{r_{\text{ISCO}}}^r (E - \Omega L) L' \, dr , \label{flux} 
\end{multline}
The angular velocity $\Omega$ of the particle is provided in Eq.(\ref{ang-vel}). In the above explicit form of $E$ and $L$ are given in Eq.(\ref{energy}) and Eq.(\ref{angular}), respectively. Using the above with $\dot{M}_0 = 2 \times 10^{-6} M_\odot \mathrm{yr}^{-1}$ \cite{Liu:2024sig}, Fig.\ref{plot-flux}\,(a) depicts the variation of the energy flux on the disk surface for different values of $\gamma$. We observed that as $\gamma$ increases, the energy flux decreases, while the ISCO radius increases. It can also be observed that for positive $\gamma$, the energy flux is lower than that of the Schwarzschild BH ($\gamma=0$), whereas for negative $\gamma$, it exceeds that of the Schwarzschild BH. As $\gamma$ decreases, the maximum flux shifts toward lower ${r}/{M}$ values, indicating that most radiation originates from within the accretion disk, consistent with findings discussed in \cite{Liu:2024sig}, regarding thin accretion disks around brane world BHs.
Assuming the disk is optically thick, and in local thermodynamic equilibrium, thermal emission is modeled as blackbody radiation \cite{Thorne1974,Joshi2014}. The effective temperature profile $\mathcal{T}(r)$ is related to the radiated flux through the Stefan-Boltzmann law \cite{Thorne1974}
\be
\mathcal{T}(r) = \left( \frac{\mathcal{F}(r)}{\sigma} \right)^{1/4},
\ee
where $\sigma$ denotes the Stefan-Boltzmann constant. Fig.(\ref{plot-flux}\,(b)) presents the radiation temperature on the disk surface for various values of $\gamma$. As with the energy flux, an increase in $\gamma$ results in a decrease in radiation temperature, and the maximum values shift toward the inner edge of the disk. For negative $\gamma$, the disk surrounding a quantum corrected BH is hotter than that around a Schwarzschild BH, whereas for positive $\gamma$, the disk is cooler compared to Schwarzschild BH.

The differential luminosity $d\mathcal{L}_\infty$ \cite{Thorne1974,Joshi2014}, which represents the radiated energy of an annular ring $dr$ reaching an observer at asymptotic infinity, is given by 
\be
\frac{d\mathcal{L}_\infty}{d(\ln r)} = 4\pi r^2 \sqrt{\frac{f(r)}{g(r)}} \, E \, \mathcal{F}(r)
\ee
The flux $\mathcal{F}$ given in Eq.(\ref{flux}) is measured locally in the fluid frame. Instead, the luminosity $\mathcal{L}_\infty$ (energy per unit time) seen by a distant observer is more relevant.  For $\gamma < 0$, the gravitational pull becomes stronger at intermediate distances, which moves the ISCO inward compared to a standard Schwarzschild BH. As a result, accreting matter orbits closer to the center before falling in, which increases the range of the flux integral. This means the accretion disk in this quantum corrected space-time has a steeper temperature gradient and a higher peak radiative flux, resulting in a harder, brighter electromagnetic emission spectrum than in the classical case.

\begin{figure*}[ht!]
\centering
  \includegraphics[width=0.44\textwidth]{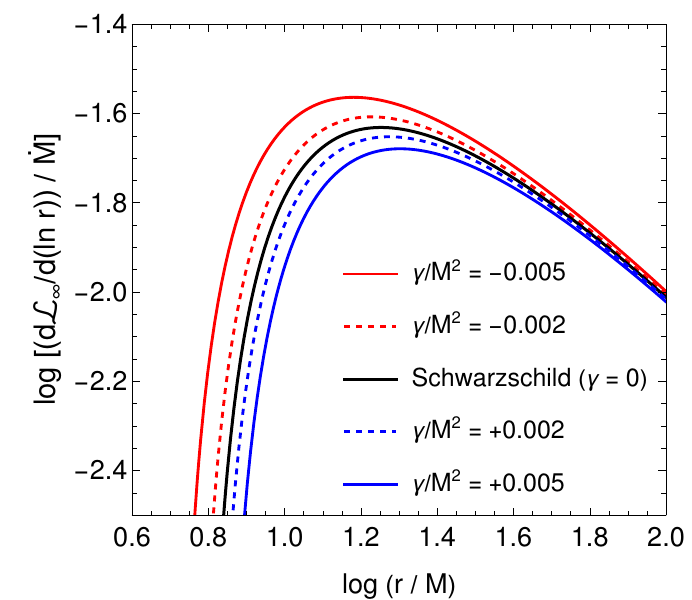}
  \includegraphics[width=0.550\textwidth]{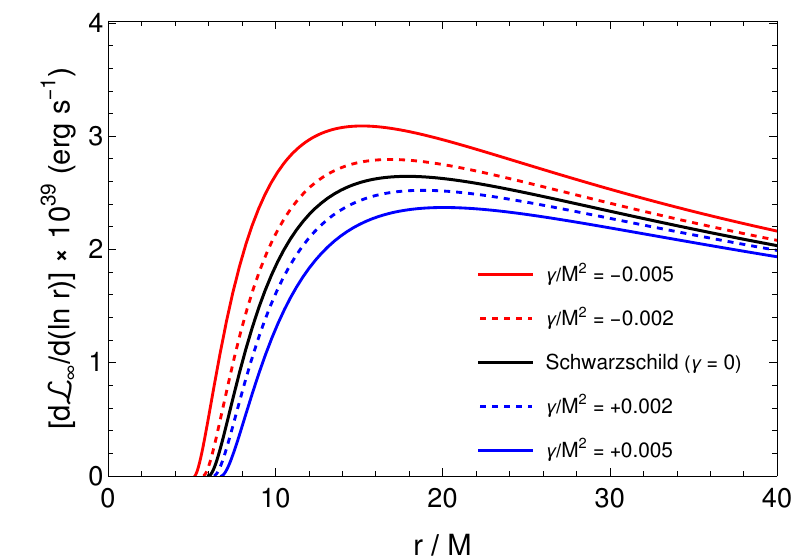}
   \caption{Differential luminosity $\left(\frac{d\mathcal{L}_\infty}{d(\text{ln}\, r)}\right)$ with the radial distance $\frac{r}{M}$ for varying values of $\gamma$.}\label{plot-lumn}
\end{figure*}

The variation of the radial distribution of the differential luminosity observed at infinity, $d\mathcal{L}_\infty/d(\ln r)$, is presented in Fig.(\ref{plot-lumn}) in both log-log and linear form. The linear plot clearly shows the dependence of the result on $\gamma/M^2$. For negative $\gamma$, the zero-luminosity inner cut-off at $r_{\mathrm{\text{ISCO}}}/M$ moves inward and the peak emission rises above the Schwarzschild baseline. For positive $\gamma$, the peak emission falls below the Schwarzschild value. The log-log plot shows that at large radii ($\log(r/M) \gtrsim 2$), all curves approach the Schwarzschild limit and exhibit the universal $r^{-1}$ power-law decay, reflecting the rapid attenuation of metric correction terms with increasing radius. Together, these figures indicate that quantum-induced modifications to the radiative output primarily influence the inner accretion disk. The linear plot uses a fixed accretion rate ($\dot{M}_0 = 2 \times 10^{-6} M_\odot \mathrm{yr}^{-1}$ \cite{Liu:2024sig}), while the normalized log-log plot provides a scale-invariant view of the shift in the inner edge and the behavior at large radii.

\section{Conclusions} \label{SEC-CONC}

In this work, we studied the geodesic structure, quasi periodic oscillatory phenomena, and thermal properties of the accretion disk for a quantum corrected Schwarzschild BH, constructed within the EFT framework \cite{Xiao:2021zly}. We examined the motion of the particle in the background of this quantum improved geometry, and computed the modified effective potential from the Lagrangian constructed for a test particle within considered background. Further, we calculated $r_{\text{ISCO}}$, and investigated how the quantum correction affects the location of the ISCO. Upon calculating the epicyclic frequencies of this quantum corrected BH, we computed QPO frequencies, corresponding to RP, WD, and ER models. Using the twin-peak QPO data from seven sources: GRO J1655-40, XTE J1550-564, XTE J1859+226, GRS 1915+105, H1743-322, M82 X-1, and Sgr A*, we performed MCMC analysis and constrained parameters associated with the quantum corrected BH. We extended our studies, and examined the effects of the quantum corrections on the thermal properties of the accretion disk.

Our investigation into the dynamics of particle motion in the vicinity of a quantum corrected Schwarzschild BH has provided valuable insights into the interplay between gravity and quantum effects. We showed that the deviations from the classical trajectories depend on the sign of $\gamma$. Using the modified effective potential, we demonstrated the influence of $\gamma$ on the stability of particle's orbit, where the two $\gamma$ dependent correction terms, having opposite signs, determines whether the quantum correction strengthens or weakens the effective gravitational attraction. We found that the sign of the quantum correction parameter plays a crucial role in determining the particle trajectories, and consequently such quantum corrections influence the stability of the circular orbits. For $\gamma>0$, we find $r_{\text{ISCO}}>6M$, i.e., the ISCO is pushed outwards to larger radii, resulting in $E_{\text{ISCO}}$ being higher, and therefore less energy is released as the particle spirals in. Similarly, for $\gamma<0$, we find $r_{\text{ISCO}}<6M$, i.e., the ISCO is pulled inward to smaller radii, resulting in $E_{\text{ISCO}}$ being lower, so more energy is released, and accretion is more efficient.


As QPO observations offer a direct way to test this EFT prediction in the strong-field regime, using twin peak QPO data for three QPO models (RP, WD, and ER models), we performed a MCMC analysis and constrained the parameters of this quantum BH. We find that for all three models, the posterior of $\gamma/M^{2}$ has negative values, whose best-fit values lie in the range $-9.7\times10^{-3}\leq\gamma/M^{2}\leq-4.9\times10^{-3}$. From this analysis, we also showed that the inferred QPO orbits are stable, as the best-fit radii lie outside the ISCO, for each best-fit value of $\gamma/M^{2}$ corresponding to all sources and all three models.

Investigation of the effects of the quantum corrections on the thermal properties of the accretion disk presented the variation of the energy flux and the radiation temperature on the disk surface on the disk surface for different values of $\gamma$. We observed that as $\gamma$ increases, both the energy flux and radiation temperature decreases. For positive $\gamma$, the energy flux and the radiation temperature are lower than that of the Schwarzschild BH, whereas for negative $\gamma$, it exceeds that of the Schwarzschild BH. As $\gamma$ decreases, the maximum flux shifts toward lower $\frac{r}{M}$ values, indicating that most radiation originates from within the accretion disk, consistent with findings discussed in \cite{Liu:2024sig}. For negative $\gamma$, the disk surrounding a quantum corrected BH is hotter than that around a Schwarzschild BH, whereas for positive $\gamma$, the disk is cooler compared to Schwarzschild BH. The study of the variation of the radial distribution of the luminosity showed that for negative $\gamma$, the zero-luminosity inner cut-off at $r_{\mathrm{\text{ISCO}}}/M$ moves inward and the peak emission rises above the Schwarzschild baseline. For positive $\gamma$, the peak emission falls below the Schwarzschild value.

Several aspects of the present analysis deserve further investigation. A natural extension of this work is the construction of the rotating counterpart of the quantum corrected BH, which would allow the effects of spin and of $\gamma$ to be disentangled, together with a joint analysis of all sources with a common value of $\gamma$ and a combination of QPO constraints with those from BH shadows, quasinormal modes, and stellar orbits. Future high-precision X-ray timing observations, which will substantially increase the number and accuracy of detected twin-peak QPOs, will further sharpen these constraints and provide an increasingly stringent test of quantum gravitational corrections in the strong-field regime.

\section*{Acknowledgements} 

V.R is currently supported by Hunan Normal University. S.K.P would like to acknowledge the support of the National Natural Science Foundation of China under Grant Nos. T2241005 and 12075059.

\section*{Data availability}

Data sharing is not applicable to this article as no data sets were generated or analyzed during the current study.

\section*{Conflict of interest} 

The authors declare no conflict of interest.
   
\bibliography{ref} 

\end{document}